\documentclass[aps,prd,twocolumn,twoside,preprintnumbers,nofootinbib,superscriptaddress]{revtex4-2}
\usepackage{amsmath, amssymb, amsfonts}
\usepackage{geometry,tikz}
\usepackage{hyperref}
\usepackage{xcolor,graphicx}
\usetikzlibrary{positioning, arrows.meta}
\def\UAB{Grup de F\'isica Te\`orica, Departament de F\'isica, Universitat Aut\`onoma de Barcelona, 
E-08193 Bellaterra (Barcelona), Spain}

\def\ICREA{ICREA, Instituci\'o Catalana de Recerca i Estudis Avan\c{c}ats,\\
Passeig de Llu\'{\i}s Companys 23, 
08010 Barcelona, Spain}

\def\SOTON{Physics and Astronomy, University of Southampton,
Southampton SO17 1BJ, U.K.}

\begin{document}

\title{Sequential Three-Higgs-Doublet Model of Flavour }

\author{Andreas Crivellin}
\email{andreas.crivellin@icrea.cat}
\affiliation{\UAB}
\affiliation{\ICREA}

\author{Stephen F.~King}
\email{king@soton.ac.uk}
\affiliation{\SOTON}

\begin{abstract}
We propose a three-Higgs-Doublet Model, controlled by a non-invertible $U(1)_X$ family symmetry, whose effective potential, after a singlet scalar is integrated out, features a nearest-neighbour structure. This results in the {\em sequential} generation of a hierarchy of vacuum expectation values which can be used to (partially) account for the observed pattern of quark and lepton masses and mixing. The three left-handed quark doublets and right-handed lepton singlets couple respectively to the three Higgs doublet ``families'', enforced by the symmetry. This gives rise to hierarchical quark and charged lepton masses and tiny neutrino masses, with small quark mixing and large lepton mixing. We perform a detailed analytic and numerical phenomenological analysis, finding that the heavy Higgs states are strongly constrained by $K^0-\bar K^0$ mixing and $B_s\to\mu^+\mu^-$ ($D^0-\bar D^0$ mixing and $B_s-\bar B_s$ mixing) for CKM generation in the down (up) sector, with lepton flavour violation (LFV) predicted to be very small. The nearest-neighbour mechanism for {\em sequentially} generating hierarchical vacuum expectation values may be extended to more Higgs doublets to better account for the observed fermion mass and mixing hierarchies with order-one couplings.
\end{abstract}

\maketitle

\section{Introduction}

The signal strength measurements~\cite{ATLAS:2022vkf,CMS:2022dwd} of the observed 125\,GeV Higgs~\cite{CMS:2012qbp,ATLAS:2012yve} as well as EW precision observables~\cite{ALEPH:2013dgf,ALEPH:2005aa,CMS:2024lrd,ATLAS:2024erm,CDF:2022hxs} agree with the Standard Model (SM) predictions (see e.g.~Ref.\cite{Reina:2025suh} for a recent review) and have thus confirmed that electroweak symmetry breaking is realized by at least one $\mathrm{SU}(2)_L$ doublet scalar with hypercharge $1/2$. While this minimal realization within the SM provides an economical and phenomenologically successful framework, it leaves many open questions, in particular concerning the origin of fermion mass hierarchies. This can point towards the possible existence of additional scalar degrees of freedom.

Two-Higgs-doublet models (2HDMs) provide the simplest extension with non-trivial Yukawa structures. They have been extensively analysed in the literature; see Ref.~\cite{Branco:2011iw} for a review. For large values of $\tan\beta=v_2/v_1$, i.e.~hierarchical vacuum expectation values (vevs), they can account for the smallness of the bottom and/or the tau Yukawa coupling with respect to the top one, depending on the specific realisation.\footnote{The 2HDM of type II can account for both hierarchies, while type X (Y) only for (relative) smallness of the tau (bottom) Yukawa.}
In a ``flavourful'' 2HDM~\cite{Altmannshofer:2016zrn, Altmannshofer:2017uvs, Altmannshofer:2018bch, Altmannshofer:2019ogm}, one Higgs doublet couples with approximately SM-like interactions to gauge bosons and third-generation fermions, while a second Higgs provides masses for the first and second generation. {Thus, the} mass hierarchy between the third generation and the first two generations can be explained by a hierarchy in vacuum expectation values of the two Higgs doublets. Similarly, a 2HDM in which one Higgs doublet couples to the top quark and the second Higgs to all other fermions~\cite{Das:1995df,Wu:1999nc,Baum:2008qm}, large ratios of the vevs can explain why the other fermions are much lighter.

The original motivation for the three-Higgs-doublet model (3HDM) was rooted in attempts to understand $CP$ violation and its relation to spontaneous symmetry breaking. In the late 1970s and early 1980s, multi-Higgs-doublet models were explored as a natural framework for \emph{spontaneous} $CP$ violation~\cite{Branco:1985pf}, where the $CP$-violating phase arises from the vevs of scalar fields. In this context, it was realised that (barring the possibility of inert doublets), only the option that one Higgs doublet couples to up-type quarks, one to down-type quarks and one to leptons satisfies natural flavour conservation~\cite{Branco:1985pf,Grossman:1994jb} or minimal flavour violation~\cite{Botella:2009pq}. Subsequent work developed a systematic, group-theoretic understanding of the symmetry and vacuum structure of multi-Higgs-doublet models, including 3HDMs~\cite{Ivanov:2012fp}. Furthermore, 3HDMs allow nontrivial flavour symmetries~\cite{Keus:2013hya} such as $Z_3$~\cite{Batra:2025amk}, $A_4$~\cite{Izawa:2022viu,Izawa:2023qay}, and $\Delta(27)$~\cite{Gerard:1982mm,Kalinowski:2021lvw} have been embedded into 3HDMs. 

A huge literature exists on the topic of 3HDMs, including the scalar potential~\cite{Barroso:2006pa, Nishi:2007nh, Ivanov:2010ww, Ivanov:2010wz, Kannike:2012pe, Ivanov:2012ry, Keus:2013hya, Maniatis:2014oza, Ivanov:2014doa, Moretti:2015cwa, Maniatis:2015gma, Pilaftsis:2016erj, Bento:2017eti, Pramanick:2017wry, deMedeirosVarzielas:2019rrp, Das:2019yad, Faro:2019vcd, Darvishi:2019dbh, Ivanov:2020jra, Carrolo:2021euy, Darvishi:2021txa, Kalinowski:2021lvw,  Bento:2022vsb, Boto:2022uwv}, $CP$ violation {together with} applications to baryogenesis or leptogenesis~\cite{Weinberg:1976hu, Ahriche:2015mea, deMedeirosVarzielas:2016rii, Ivanov:2018ime, Chakraborty:2019zas, Davoudiasl:2021syn}, dark matter candidates due to inert doublets~\cite{Grzadkowski:2009bt, Keus:2014jha, Cordero:2017owj, Cordero-Cid:2018man, Aranda:2019vda, Khater:2021wcx, Kuncinas:2022whn}, collider phenomenology of the additional Higgs states~\cite{Akeroyd:2012yg, Merchand:2016ldu, Camargo-Molina:2017klw, Akeroyd:2018axd, Akeroyd:2019mvt, Chakraborti:2021bpy, Ivanov:2021pnr}, as well as other phenomenological implications~\cite{Grimus:2007if, Akeroyd:2016ssd, Solberg:2018aav, Akeroyd:2020nfj, Logan:2020mdz}, and flavour phenomenology~\cite{Grossman:1994jb, Cree:2011uy, Hartmann:2014ppa, Yagyu:2016whx, Penuelas:2017ikk, Hernandez:2021iss, Das:2021oik, Boto:2021qgu, Das:2022gbm, Boto:2023nyi}. Recently, a ``generational'' 3HDM was proposed in which each of the three Higgs doublets couples with a rank-one matrix in flavour space to each generation controlled by a softly broken $U(1)^3$ symmetry, where both the Higgs doublet vev hierarchy
and the rank-one fermion textures were {\it ad hoc} assumptions~\cite{Altmannshofer:2015esa,Altmannshofer:2025pjj}.
Here we shall generate such a vev hierarchy dynamically using the idea of 
nearest-neighbour interactions {among} the three Higgs doublets
enforced by family symmetry and an extra singlet.
It is worth remarking that 
nearest-neighbour interactions are extremely common in physics, biology and everyday life, as in, for example, {the Ising model}, DNA base pairing and the murmuration of starlings. With such nearest-neighbour interactions, the resulting {{\em sequentially} generated hierarchical} three Higgs doublet vevs will help to {account for} the three fermion mass hierarchies. 
We call this the sequential 3HDM (S3HDM).

In this paper, then, we propose the S3HDM involving also a singlet scalar $S$, charged only under a non-invertible $U(1)_X$ symmetry, 
where the effective Higgs potential features a symmetry-enforced nearest-neighbour structure, leading to a dynamically generated hierarchy of vevs for the three Higgs doublets. This pattern of the vevs is then responsible for the inter-family quark and lepton mass hierarchy. 
With a suitable choice of $U(1)_X$ charges,
the three Higgs doublet ``families' couple, respectively, to each 
{\em left-handed} quark doublet 
and {\em right-handed} lepton singlet field, while 
the {\em right-handed} quark singlets 
and {\em left-handed} lepton doublets are neutral under the $U(1)_X$, leading to small quark mixing and large lepton mixing.
We discuss the scalar potential, the Higgs mass spectrum and flavour-changing couplings, and provide simple analytic formulae for tree-level Higgs-mediated processes. We then perform a full phenomenological analysis, finding that the new heavy Higgses are strongly constrained {by} $K^0-\bar K^0$ mixing and $B_s\to\mu^+\mu^-$ ($D^0-\bar D^0$ mixing and $B_s-\bar B_s$ mixing) from quark mixing in the down (up) sector. 

The layout of the remainder of the paper is as follows. In Sec.~\ref{model} we propose and develop the S3HDM model. After a brief overview of the model,  we then discuss the scalar sector, starting with the nearest-neighbour effective potential, controlled by the $U(1)_X$ symmetry and the singlets, and then introduce first the quark model, then the lepton model, showing how sequential mass generation arises from characteristic triangular forms of mass matrices.
In Sec.~\ref{sec:massspectrum} we then discuss the physical Higgs spectrum, 
and its coupling to the fermions. 
The model features flavour-changing neutral currents (FCNCs), since up- and down-type quarks couple to the same three Higgs doublets, but their effects are suppressed due to the flavour structure. In section~\ref{approx} we make some 
approximate analytic estimates of flavour-changing processes due to tree-level heavy Higgs exchange, which provide insight into the detailed numerical results which follow in the next section.
We then perform a full phenomenological analysis in Sec.~\ref{sec:pheno}, including our numerical results. The model may be extended to include more Higgs doublets 
with nearest-neighbour interactions and hierarchical vevs as discussed 
in Sec.~\ref{sec:extension}. Sec.~\ref{sec:conclusion} concludes the paper.

\section{A Sequential 3HDM as the Origin of Flavour Hierarchies}
\label{model}

\begin{figure}[t]
    \centering
    \includegraphics[width=0.5\textwidth]{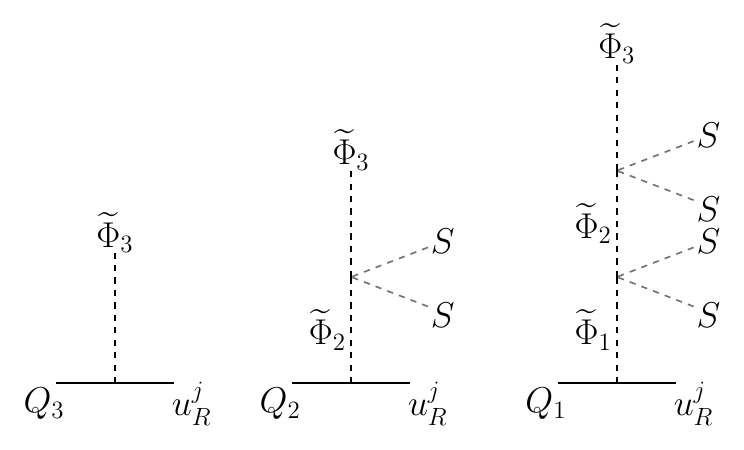}
    \caption{Diagrammatic {representation of the} origin of the up-type quark Yukawa matrix, in the S3HDM when the scalar singlet $S$ is replaced by its vev in the effective theory, where the quark doublets carry family charge.}
    \label{fig:yukawa_up_diagram}
\end{figure}

\begin{figure}[t]
    \centering
    \includegraphics[width=0.5\textwidth]{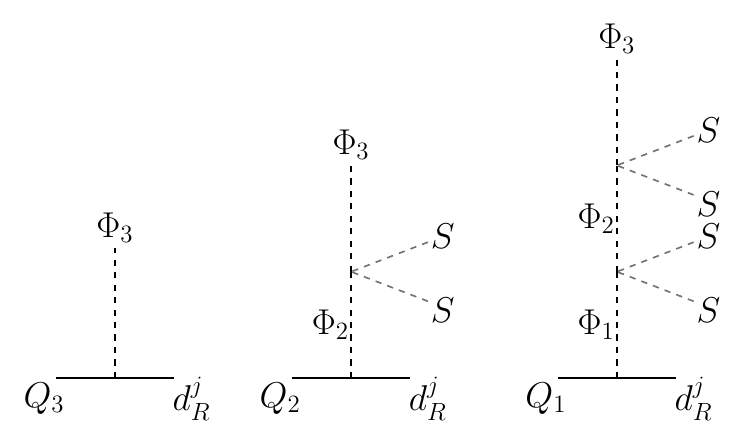}
    \caption{Diagrammatic {representation of the} origin of the down-type quark Yukawa matrix in the S3HDM, when the scalar singlet $S$ is replaced by its vev in the effective theory, where the quark doublets carry family charge.}
    \label{fig:yukawa_down_diagram}
\end{figure}

\subsection{Overview of the model}

The idea of the model is that each of the three quark doublets $Q_i$ of the $i$-th family couples exclusively to a particular Higgs doublet ``family''
$\Phi_i$, where each Higgs doublet is {\em sequentially} coupled to its neighbour via Higgs singlets $S$, leading to an explanation of the inter-generational quark mass hierarchies {via the induced vev hierarchies}. This is shown diagrammatically by the Froggatt-Nielsen~\cite{Froggatt:1978nt} (FN) type diagrams in Figs.~\ref{fig:yukawa_up_diagram},  ~\ref{fig:yukawa_down_diagram}, for the quarks, where the couplings are enforced by a non-invertible $U(1)_X$ family symmetry. Usually FN diagrams involve extra super-heavy vector-like quarks along the fermion lines in order to generate the quark mass hierarchies~\cite{Froggatt:1978nt}, but here, following~\cite{Allanach:1997ha,Calibbi:2012at}, we shall assume that this is achieved with extra super-heavy Higgs doublets along the Higgs line.
\footnote{
In general, $N$ Higgs doublets may be introduced in order to fully generate the necessary hierarchies, but here we restrict our analysis to the simplest choice $N=3$.}

The FN diagrams in Figs.~\ref{fig:yukawa_up_diagram},  ~\ref{fig:yukawa_down_diagram} lead to a hierarchy of quark masses,
{assuming dimensionless couplings of order unity},
\begin{align}
    m^q_{3} & \sim v, \ \ \ \ m^q_{2}\sim \left( \frac{v_S^2}{M_2^2}\right) v, \nonumber \\
    m^q_{1} & \sim 
\left( \frac{v_S^2}{M_1^2}\right)\left( \frac{v_S^2}{M_2^2}\right) v,
\end{align}
and left-handed (LH) quark mixing angles,
\begin{align}
 \theta^q_{12} & \sim \left(\frac{v_S^2}{M_1^2}\right), \ \ 
    \theta^q_{23}\sim \left(\frac{v_S^2}{M_2^2}\right), \nonumber \\
    \theta^q_{13} & \sim
\left( \frac{v_S^2}{M_1^2}\right)\left( \frac{v_S^2}{M_2^2}\right),
\end{align}
where $q=u,d$ and $v\sim v_3$ is the SM Higgs vev, where we assume the scalar singlet $S$ vev $v_S$ satisfies $v_S^2\ll M_i^2$, with $M_i$ being the Higgs doublet masses.

The quark diagrams in Figs.~\ref{fig:yukawa_up_diagram},  ~\ref{fig:yukawa_down_diagram} imply small quark mixing angles, and are therefore not suitable for describing the large mixing in the lepton sector. For the leptons we shall instead allow each of the lepton doublets $L_j$ to freely couple to all the three Higgs doublet ``families''
$\Phi_i$, which allows large left-handed lepton mixing.
The charged lepton mass hierarchy is then achieved by requiring that the charged lepton $e_R^i$ of the $i$-th family couples exclusively to a particular Higgs doublet ``family''
$\Phi_i$. Small neutrino masses and large lepton mixing then result from the Weinberg operator, which may have an ultraviolet completion in terms of the type I seesaw mechanism, involving right-handed neutrinos which may have zero family charges and an anarchical Majorana mass matrix, or have similar couplings to the right-handed charged leptons and hence hierarchical right-handed neutrino masses.

The goal of this paper is therefore to fully analyse the consequences of {the} rather minimal {\em sequential} 3HDM (S3HDM), with a particular focus on flavour-changing processes due to the exchange of the extra heavy Higgs states. With only three scalar doublets, it is possible to analyse the Higgs mixing matrices in full detail, and to show how an effective hierarchy of Higgs vevs emerges from the nearest-neighbour Higgs interactions, which gives an alternative (and equivalent) picture to the FN diagrams based on Higgs-line mixing~\cite{Allanach:1997ha,Davighi:2022fer,Davighi:2022bqf}, which may be regarded as expressing the perturbative diagonalisation of the bilinear Higgs doublet mass matrix. These two pictures, the FN picture with Higgs-line mixing and the effective Higgs vev picture, are approximately equivalent at the level of small Higgs mixing, which is adequate for most purposes. However, for analysing flavour-changing couplings, it is necessary to work in the Higgs vev picture.

\subsection{The Scalar Sector of the Model}

Let us now discuss in detail the bilinear effective three-Higgs-doublet mixing matrix, and show how the nearest-neighbour interactions, combined with an assumption about the third Higgs doublet having a much smaller mass than the others, lead to hierarchical effective vevs. Then we subsequently propose a model of quarks which realises this scenario, subsequently extended to the lepton sector, before analysing the flavour-changing physics.

The scalar sector consists of three SU(2)$_L$ Higgs doublet ``families'' $\Phi_i$, with hypercharge $Y=1/2$. In addition, we introduce a complex scalar $S$, which is a SM singlet,
\begin{equation}
    \Phi_1,\ \Phi_2,\ \Phi_3 \sim (\mathbf{2}, +\tfrac12),\qquad
S \sim (\mathbf{1},0).
\end{equation}
However, we will shortly assume the singlet to be heavy such that it can be integrated out and our particle content then reduces to that of a 3HDM. We further impose a U(1)$_X$ symmetry\footnote{Later this will become a non-invertible symmetry, but for now we may regard it as a standard global U(1)$_X$ family symmetry. Note that, once promoted to an invertible symmetry, $S$ may be taken to be a real scalar field, without a resulting Goldstone boson~\cite{Ding:2026sfm}, allowing more terms in the scalar potential. However, as we disregard these terms anyway in our phenomenological analysis, we will not consider this further here. } under which the Higgs doublets have integer charges
\begin{equation}
    Q_X(\Phi_1)=-2,\;  Q_X(\Phi_2)=-1,\;  Q_X(\Phi_3)=0,
    \label{Phicharges}
\end{equation}
and the singlet $S$ carries a half-integer U(1)$_X$ charge, $Q_X(S)=-1/2$. SM gauge invariance in conjunction with the U(1)$_X$ symmetry allows only diagonal bi-linear mass terms
\begin{equation}
\label{diag}
V_{M_{i}^2} =
\sum_{i=1}^3 M_{i}^2\,\Phi_i^\dagger\Phi_i\,,
\end{equation}
for the Higgs doublets. We suppose that $M^2_3<0$, while $M_1^2,M_2^2>0$, so that EWSB is driven predominantly by the $\Phi_3$ vev.

Since $|Q_X(S)|=|Q_X(\Phi_2)|/2$, only quartic nearest-neighbour interactions between the doublets of the form
\begin{equation}
\label{VphiS}
V_{\Phi^2 S^2} =
\kappa_{23}\,S^2\,\Phi_2^\dagger\Phi_3
+ \kappa_{12}\,S^2\,(\Phi_1^\dagger\Phi_2)
+ \text{h.c.}\,,
\end{equation}
are allowed.\footnote{If we had assumed instead that $|Q_X(S)|=|Q_X(\Phi_2)|$, next-to-nearest-neighbour interactions $\kappa_{13}\,S^2\,\Phi_1^\dagger\Phi_3$ would also have been allowed by the symmetries of the model.} In addition, we have the $SS^{\dagger}$, $(SS^\dagger)^2$ and $\Phi_i^\dagger \Phi_i SS^\dagger$ terms where U(1)$_X$ invariance is satisfied within the singlet terms. Gauge invariance also allows the following quartic interactions between different Higgs
doublets:
\begin{align}
V_{4,\Phi\Phi} =& \frac{\lambda_1}{2} (\Phi_1^\dagger\Phi_1)^2
+ \frac{\lambda_2}{2} (\Phi_2^\dagger\Phi_2)^2
+ \frac{\lambda_3}{2} (\Phi_3^\dagger\Phi_3)^2
\nonumber\\&
+(\Phi_3^\dagger\Phi_3)(\lambda_{23} (\Phi_2^\dagger\Phi_2)
+ \lambda_{13} (\Phi_1^\dagger\Phi_1))\label{V4}\\&  
+ \lambda_{12} (\Phi_1^\dagger\Phi_1)(\Phi_2^\dagger\Phi_2) \nonumber
+ \lambda'_{23} (\Phi_2^\dagger\Phi_3)(\Phi_3^\dagger\Phi_2)\nonumber\\
&+ \lambda'_{13} (\Phi_1^\dagger\Phi_3)(\Phi_3^\dagger\Phi_1)
+ \lambda'_{12} (\Phi_1^\dagger\Phi_2)(\Phi_2^\dagger\Phi_1)\nonumber\\
&+ \lambda_{1232} ((\Phi_1^\dagger\Phi_2)(\Phi_3^\dagger\Phi_2)+(\Phi_2^\dagger\Phi_1)(\Phi_2^\dagger\Phi_3))\,.\nonumber
\end{align}

Finally, we consider the singlet scalar potential
\begin{align}
V_S=M_S^2S^{\dagger}S+\lambda_S
(S^{\dagger}S)^2.
\end{align}
Assuming $M_S^2<0$ and $\lambda_S>0$, with $|M_3^2|\ll |M_S^2|$, the singlet develops a large vev $v_S$, which leads naturally to a heavy scalar $S$ (compared to the weak scale) with small mixing with the doublet Higgses. We further assume that $v\ll v_S <M_{1,2} < m_S$,
where $m_S$ is the physical $S$ boson mass.
\footnote{This is to avoid the complication of having to consider the $S$ boson field in the effective theory. In fact the nearest-neighbour mechanism goes through even in the more natural case $v\ll v_S\sim m_S <M_{1,2} $, where the lighter singlet boson could lead to additional phenomenological effects.}
We can then integrate out the physical $S$ boson field, 
from Eq.~\eqref{VphiS}, retaining only its vev, and obtain the full set of diagonal and off-diagonal mass terms
\begin{align}
V_{M^2} =&
- m_{12}^2\,(\Phi_1^\dagger\Phi_2+\Phi_2^\dagger\Phi_1)
- m_{23}^2(\Phi_2^\dagger\Phi_3+\Phi_3^\dagger\Phi_2)
\nonumber
\\&
+ \sum_{i=1}^3 M_i^2\,\Phi_i^\dagger\Phi_i\,,
\label{massterms}
\end{align}
where~\footnote{Note that we followed here the usual 2HDM convention and took the sign of $m_{12}^2$ and $m_{23}^2$ to be negative~\cite{Branco:2011iw}.}
\begin{equation}
m_{ij}^2=-\kappa_{ij} v_S^2.
\label{mij}
\end{equation}

%\subsection{Higgs Doublet Mass Matrix}
Below the singlet scale, the diagonal mass terms in Eq.~\eqref{diag} and the effective off-diagonal bilinear mass terms in Eq.~\eqref{massterms} for the Higgs doublets resemble a 3HDM with nearest-neighbour interactions,
\begin{equation}
{{\cal L}_{{M^2}}} =  - {\mkern 1mu} {\left( \!\!{\begin{array}{*{25}{c}}
{{\Phi _1}}\\
\begin{array}{l}
{\Phi _2}\\
{\Phi _3}
\end{array}
\end{array}} \!\!\right)^{\!\! \dagger}}\!\!\!\left( {\begin{array}{*{25}{c}}
{M_1^2}&{-m_{12}^2}&0\\
{-m_{12}^2}&{M_2^2}&{-m_{23}^2}\\
0&{-m_{23}^2}&{M_3^2}
\end{array}} \right)\!\!\left( \!\!{\begin{array}{*{25}{c}}
{{\Phi _1}}\\
\begin{array}{l}
{\Phi _2}\\
{\Phi _3}
\end{array}
\end{array}}  \!\!\right)\, .
\label{Phimass2}
\end{equation}
We can diagonalize this matrix via an orthogonal matrix $O$ as 
\begin{align}
    O M^2 O^T = \mathrm{diag}({M}_1^{'2}, {M}_2^{'2}, {M}_3^{'2})\,,
\label{OMOT}
\end{align}
with the primed mass eigenstates
\begin{align}
\label{O}
\begin{pmatrix}
    \Phi'_1 \\ \Phi'_2 \\ \Phi'_3
    \end{pmatrix} =  O \begin{pmatrix}
    \Phi_1 \\ \Phi_2 \\ \Phi_3
    \end{pmatrix} .
\end{align}
The orthogonal matrix can be parameterised in the usual way by three rotations, $O=R_{12}R_{13}R_{23}$,
\begin{align}
O&= \begin{pmatrix}  
    c_{12} & -s_{12} & 0\\
    s_{12} & c_{12} & 0\\
    0 & 0 & 1
    \end{pmatrix}\begin{pmatrix}
    c_{13} & 0 & -s_{13} \\
    0 & 1 & 0\\
    s_{13} & 0 & c_{13}
    \end{pmatrix}\begin{pmatrix}
    1 & 0 & 0\\
    0 & c_{23}& -s_{23}\\
    0 & s_{23} & c_{23}
    \end{pmatrix} 
    \label{3R}
\end{align}
where $c_{ij}=\cos \theta_{ij}$, $s_{ij}=\sin \theta_{ij}$.

Assuming $|m_{ij}^2|\ll |M_i^2-M_j^2|$, we can diagonalise the matrix 
perturbatively, neglecting terms of $\mathcal{O}(\varepsilon^3)$,
where $\varepsilon$ represents any of the four small real parameters,
\begin{align}
\varepsilon_{23}= \frac{m_{23}^2}{\Delta M^2_{23}}, \
\varepsilon'_{12} = \frac{m_{12}^2}{\Delta M^2_{12}}, \nonumber \\
\varepsilon'_{23} = \frac{m_{23}^2}{\Delta M^2_{13}}, \
\varepsilon_{12} = \frac{m_{12}^2}{\Delta M^2_{13}},
\label{epsilon}
\end{align}
where $\Delta M^2_{ij}=M^2_i-M^2_j$ (so $\Delta M^2_{23}=M_2^2-M_3^2$, $\Delta M^2_{12}=M_1^2-M_2^2$, $\Delta M^2_{13}=M_1^2-M_3^2$, which are all positive for $M_1^2>M_2^2>M_3^2$).\footnote{As we shall see later, non-degeneracy $M_i^2\neq M_j^2$ for $i\neq j$ is guaranteed in our model.}

We find the orthogonal matrix to second order in $\varepsilon$,
\begin{align}
\small{
O \approx
\begin{pmatrix}
1 - \tfrac{1}{2}\varepsilon^{'2}_{12}
& -\varepsilon'_{12}
&  \varepsilon'_{23}\varepsilon'_{12}\\
\varepsilon'_{12}
& 1 - \tfrac{1}{2}(\varepsilon_{23}^2 + \varepsilon^{'2}_{12})
& -\varepsilon_{23} \\
\varepsilon_{23}\varepsilon_{12}
& \varepsilon_{23}
& 1 - \tfrac{1}{2}\varepsilon^{2}_{23}
\end{pmatrix}}.
\end{align}
This corresponds to a small-angle approximation,
\begin{align}
\small{
O \approx
\begin{pmatrix}
1 - \tfrac{1}{2}\theta^{2}_{12}
& -\theta_{12}
&  -\theta_{13}+\theta_{12}\theta_{23}\\
\theta_{12}
& 1 - \tfrac{1}{2}(\theta_{23}^2 + \theta^{2}_{12})
& -\theta_{23} \\
\theta_{13}
& \theta_{23}
& 1 - \tfrac{1}{2}\theta^{2}_{23}
\end{pmatrix}}.
\label{smallangle}
\end{align}
Since not all the $\varepsilon$ parameters are independent, $\varepsilon'_{23}$ may be eliminated to yield
\begin{align}
    \theta_{12}\approx \varepsilon'_{12},\ \ 
    \theta_{23}\approx \varepsilon_{23},\ \ 
    \theta_{13}\approx \varepsilon_{23}\varepsilon_{12}.
\end{align}

The mass squared eigenvalues are,
\begin{equation}
\begin{aligned}
{M}_1^{'2} &= M_1^2 + \varepsilon'_{12} m_{12}^2 , \\
{M}_2^{'2} &= M_2^2 + \varepsilon_{23} m_{23}^2 - \varepsilon'_{12}m_{12}^2, \\
{M}_3^{'2} &= M_3^2 - \varepsilon_{23} m_{23}^2.
\end{aligned}
\end{equation}
If we assume that $M^{'2}_3<0$ together with
\begin{align}
    M_{1,2}^2\gg |M_3^2|,
    \label{Mapprox}
\end{align}
only the lightest doublet $
{\Phi}^\prime_3 $ will develop a vev, 
once the quartic couplings are included,  and may be identified with the SM Higgs doublet with the usual electroweak vev $v$,
 \begin{equation}
\langle {\Phi}'_3 \rangle  = \frac{v}{\sqrt{2}},
\qquad
\langle {\Phi}'_2 \rangle = \langle {\Phi}'_1\rangle = 0.
\label{eq:vevHL}
\end{equation}
Thus the mass eigenstate basis is also the so-called ``Higgs basis'' where only the third doublet has a vev in the approximation $v\ll M_{1,2}$. The lightest doublet eigenvector is given by the third row of $O$, up to an overall normalisation,
\begin{align}
{\Phi}'_3 &\approx
\Phi_3
+ \varepsilon_{23}\,\Phi_2
+ \varepsilon_{23}\varepsilon_{12}\,\Phi_1\,,\\
{\Phi}'_3  &\approx
\Phi_3
+ \theta_{23}\,\Phi_2
+ \theta_{13}\,\Phi_1
\, .
\label{eq:HL}
\end{align}
In terms of the original fields, $ \Phi_i$, the vevs $\langle \Phi_i \rangle = v_i$ are obtained by inverting Eq.~\eqref{O}, and are hierarchical
\begin{align}
v_3 &\approx {v},\ \
v_2 \approx \varepsilon_{23}\,{v},\ \
v_1 \approx \varepsilon_{23}\varepsilon_{12}\,{v}, \label{eq:vevphi}\\
{\rm or}\ \ \ \ \ \ \ \ v_3 &\approx {v},\ \
v_2 \approx \theta_{23}\,{v},\ \
v_1 \approx \theta_{13}\,{v}.
\label{eq:vevphi2}
\end{align}
We also find from the mass matrix~\footnote{Note that the vevs $v_1,v_2$ are independent of $\theta_{12}\approx \varepsilon'_{12}$.
This is equivalent to the statement that the ``Higgs basis'' can be achieved by only using two rotations $R_{13}R_{23}$. The remaining rotation $\theta_{12}$ may be determined from the mass matrix. This procedure may be readily generalised to large angles, as discussed later, although small angles and hierarchical vevs are motivated in this model.
}
\begin{equation}
\theta_{12}\approx \varepsilon'_{12}\approx \frac{v_1}{v_2}\frac{M_1^2}{M_1^2-M_2^2}\approx \frac{v_1}{v_2},
\label{theta12}
\end{equation}
for $M_2\ll M_1$.
Hence
\begin{equation}
v_1\ll v_2\ll v_3.
\label{eq:vevhierarchy}
\end{equation}
This framework therefore provides a mechanism for generating hierarchical Higgs vevs. 

Alternatively, the effective hierarchical vevs 
$\langle \Phi_i \rangle = v_i$ 
are readily seen to emerge from the
Froggatt-Nielsen (FN) diagrams~\cite{Froggatt:1978nt} in Figs.~\ref{fig:yukawa_up_diagram},  ~\ref{fig:yukawa_down_diagram}, leading to
\begin{align}
  v_2&\approx \frac{m_{23}^2}{M_2^2}\, v_3=-\frac{\kappa_{23}v_S^2}{M_2^2}\, v_3, \nonumber\\
  v_1&\approx \frac{m_{12}^2}{M_1^2}\, v_2=-\frac{\kappa_{12}v_S^2}{M_1^2}\, v_2,
  \label{FN}
\end{align}
in agreement with the above results in Eqs.~\eqref{mij}, \eqref{epsilon} and~\eqref{eq:vevphi}.

\subsection{The Quark Sector of the Model}

The quark sector consists of three families of left-handed doublets and right-handed singlets labelled by a family index $i=1,2,3$,
\[
Q_L^i \sim (\mathbf{2},+\tfrac16),\ \
u_R^i \sim (\mathbf{1},+\tfrac23),\ \
d_R^i \sim (\mathbf{1},-\tfrac13).
\]
The first and second family left-handed quark doublets
transform under the
{\it same} horizontal $U(1)_X$ symmetry
introduced for the scalar sector in the previous subsection and
are distinguished by integer charges,
\begin{equation}
   Q_X(Q_L^1)=2,\ Q_X(Q_L^2)=1,\ Q_X(Q_L^3)=0,
   \label{quarkdoubletsU1}
\end{equation}
while the right-handed quark singlets do not carry any charges,
\begin{equation}
Q_X(u_R^i)=0,\ Q_X(d_R^i)=0.
\end{equation}
These assignments are chosen in order to lead to hierarchical quark masses for the three families, with small quark mixing angles, as we shall see.

The up-type quarks couple to 
the charge conjugated Higgs doublets, $\tilde\Phi_a$ with $Y=-1/2$, where $\tilde\Phi_a = i\sigma_2 \Phi_a^\ast$ are Higgs doublets with opposite $U(1)_X$ charges and hypercharges compared to $\Phi_a$. From Eq.~\eqref{Phicharges},
\begin{equation}
    Q_X(\tilde \Phi_1)=2,\;  Q_X(\tilde \Phi_2)=1,\;  Q_X(\tilde \Phi_3)=0.
    \label{Phitildecharges}
\end{equation}
In the present set-up, a Yukawa term of the form $\overline{Q}_i \tilde\Phi_a u_R^j$ is allowed if the total $U(1)_X$ charge is zero:
\begin{equation}
-Q_X(Q_i) + Q_X(\tilde \Phi_a) +Q_X(u_R^j) = 0.
\end{equation}
Since $Q_X(u_R^j)=0$, this reduces to
\begin{equation}
-Q_X(Q_i) + Q_X(\tilde \Phi_a) = 0,
\label{eq:up-selection}
\end{equation}
which is satisfied for $i=a=1,2,3$.
However, the down-type quark couplings involve the original Higgs doublets 
with $Y=+1/2$ and 
a Yukawa term $\overline{Q}_i \Phi_a d_R^j$ is allowed only if 
\begin{equation}
-Q_X(Q_i) + Q_X(\Phi_a) = 0.
\end{equation}
Since $\tilde\Phi_a$ has opposite charges compared to $\Phi_a$, it is clear that $U(1)_X$ would only allow this term for $i=a=3$.

In order to overcome this 
we shall assume that $U(1)_X$ is a non-invertible symmetry, which identifies opposite charges~\cite{Ding:2026sfm}. This allows us to keep the same 3HDM as already discussed and avoids having to extend the Higgs sector. The group $U(1)_X$ has a nontrivial outer automorphism which identifies opposite charges
\begin{equation}
Q_X \mapsto -Q_X .
\end{equation}
Gauging this automorphism identifies elements of opposite charge. Thus the above charges 1 and -1 are treated as the same charge [1], while the charges 2 and -2 are treated as the same charge [2].
An operator is allowed if and only if the fusion of the orbit labels of all
fields appearing in the operator contains the trivial orbit $[0]$.
This replaces the additive charge conservation of group-like symmetries.

In light of the above discussion
we henceforth assume that $U(1)_X$ is a non-invertible symmetry, with the three quark doublets $Q_{1,2,3}$ carrying non-invertible charges $[2],[1],[0]$, and coupling to both $\tilde{\Phi}_{1,2,3}$ 
and ${\Phi}_{1,2,3}$, which both have
non-invertible charges $[2],[1],[0]$,
respectively, 
\begin{equation}
   Q_X(Q_1)=[2],\ Q_X(Q_2)=[1],\ Q_X(Q_3)=[0], 
   \label{quarkdoublets}
\end{equation}
\begin{equation}
   Q_X(\Phi_1)=[2],\ Q_X(\Phi_2)=[1],\ Q_X(\Phi_3)=[0],
   \label{PhichargesNI}
\end{equation}
\begin{equation}
   Q_X(\tilde \Phi_1)=[2],\ Q_X(\tilde \Phi_2)=[1],\ Q_X(\tilde \Phi_3)=[0],
   \label{PhitildechargesNI}
\end{equation}
while the right-handed quark singlets have zero charges,
\begin{equation}
  Q_X(u_R^i)=Q_X(d_R^i)=[0]\ .  
\end{equation}
This allows 
both up-type and down-type Yukawa interactions:
\begin{equation}
\begin{array}{cc}
\mathcal{L}_Y^{u} =
 -\,\overline{Q}_1\,Y^{u}_{1j}\,\tilde\Phi_1\,u_R^j
-\,\overline{Q}_2\,Y^{u}_{2j}\,\tilde\Phi_2\,u_R^j \\
-\,\overline{Q}_3\,Y^{u}_{3j}\,\tilde\Phi_3\,u_R^j
+ \text{h.c.}\, .
\label{eq:U1-up}
\end{array}
\end{equation}
\begin{equation}
\begin{array}{cc}
\mathcal{L}_Y^{d} =
 -\,\overline{Q}_1\,Y^{d}_{1j}\,\Phi_1\,d_R^j
-\,\overline{Q}_2\,Y^{d}_{2j}\,\Phi_2\,d_R^j \\
-\,\overline{Q}_3\,Y^{d}_{3j}\,\Phi_3\,d_R^j
+ \text{h.c.}\,,
\label{eq:NIU1-up}
\end{array}
\end{equation}
The Yukawa Lagrangians above may be expressed as an upper triangular matrix by rotating the right-handed quark fields $q_R=u_R,d_R$ which does not mix the doublet scalars $\Phi_i$ which are common to each row of the matrix, 
\begin{equation}
\mathcal{L}_Y^{d } =
 -
 \!\!\left( \!\!{\begin{array}{*{1}{c}}
{{\overline{Q}_1}}\\
\begin{array}{l}
{\overline{Q}_2}\\
{\overline{Q}_3}
\end{array}
\end{array}}  \!\!\right)^T
\begin{pmatrix}
\Phi_1\,Y^{d}_{11} & \Phi_1\,Y^{d}_{12} & \Phi_1\,Y^{d}_{13} \\
0 & \Phi_2\,Y^{d}_{22} & \Phi_2\,Y^{d}_{23} \\
0 & 0 & \Phi_3\,Y^{d}_{33}
\end{pmatrix}
\!\!\left( \!\!{\begin{array}{*{25}{c}}
{{d_R^1}}\\
\begin{array}{l}
{d_R^2}\\
{d_R^3}
\end{array}
\end{array}}  \!\!\right).
\label{eq:MPhiq0}
\end{equation}
with a similar expression for the up-type couplings with $d_R^i\rightarrow u_R^i$
and $\Phi\rightarrow \tilde \Phi$.

The resulting mass matrices have the upper-triangular form,
\begin{equation}
M^q= \frac{1}{\sqrt{2}}
\begin{pmatrix}
v_1\,Y^{q}_{11} & v_1\,Y^{q}_{12} & v_1\,Y^{q}_{13} \\
0 & v_2\,Y^{q}_{22} & v_2\,Y^{q}_{23} \\
0 & 0 & v_3\,Y^{q}_{33}
\end{pmatrix},
\label{eq:Mu-U1p}
\end{equation}
where 
the diagonal elements can be made real by rephasing the right-handed quarks. The desired hierarchical row structure is proportional to the vevs $(v_1, v_2, v_3)$
in Eq.~\eqref{eq:vevphi}, or equivalently Eq.~\eqref{FN}.
The quark mass matrices can  equivalently be regarded as emerging from the FN diagrams in Figs.~\ref{fig:yukawa_up_diagram},  ~\ref{fig:yukawa_down_diagram}.

Given the hierarchy of vevs in Eq.~\eqref{eq:vevphi}, it is apparent that the mass eigenvalues are approximately given by,
\begin{equation}
    \begin{aligned}
    m_u \simeq \frac{v_1}{\sqrt{2}}\,{Y_{11}^{u}},\;
m_c \simeq \frac{v_2}{\sqrt{2}}\,{Y_{22}^{u}},\;
m_t \simeq \frac{v_3}{\sqrt{2}}\,{Y_{33}^{u}},\\
m_d \simeq \frac{v_1}{\sqrt{2}}\,{Y_{11}^{d}},\;
m_s \simeq \frac{v_2}{\sqrt{2}}\,{Y_{22}^{d}},\;
m_b \simeq \frac{v_3}{\sqrt{2}}\,{Y_{33}^{d}}.   \end{aligned}
\label{quarkmasses}
\end{equation}
Note that this means that the flavour diagonal Yukawa couplings $Y_{ii}^{q}$ are real. If we assume that $Y_{ii}^{q}\lesssim 1$ on grounds of perturbativity, then we obtain lower limits on the vevs
\begin{align}
    v_1\gtrsim \sqrt{2}m_d\gtrsim 5 \ {\rm MeV},\  
    v_2\gtrsim \sqrt{2}m_c \gtrsim 2 \ {\rm GeV}, 
    \label{vev_limits_1}
\end{align}
where we recall that $v_3\approx  v = 246 \ {\rm GeV}$. Note that it is inevitable that there will be some small Yukawa couplings in this model, to account for $m_b\ll m_t$ and $m_s\ll m_c$, which would motivate an extension of the model by including further Higgs doublets, but for now we shall accept having some small Yukawa couplings.

We use the convention in which we diagonalise the quark mass matrices as
\begin{equation}
   M^q_{\rm diag}= U^{q\dagger}_L M^q U^q_R\,.\label{QMMdiag}
\end{equation}
 The CKM matrix is then given by
\begin{equation}
V_{{\rm{CKM}}}=U^{u\dagger}_L
U^{d}_L
\end{equation}
where the off-diagonal elements of the rotation matrices $U_L^q$ are given by
\begin{equation}
(U_L^{q})_{12} \approx \frac{v_1}{v_2}\frac{Y^{q}_{12}}{Y^{q}_{22}},\;
(U_L^{q})_{23} \approx \frac{v_2}{v_3}\frac{Y^{q}_{23}}{Y^{q}_{33}},\;
(U_L^{q})_{13} \approx \frac{v_1}{v_3}\frac{Y^{q}_{13}}{Y^{q}_{33}},
\end{equation}
corresponding to 6 complex parameters in our model. However,
not all of these 6 complex phases are physical.

In terms of the PDG angles, we find the quark mixing angles
\begin{equation}
\begin{array}{c}
\theta^{\rm CKM}_{12} \approx\frac{{{v_1}}}{{{v_2}}}\left| {\frac{{Y_{12}^{d}}}{{Y_{22}^{d}}} - \frac{{Y_{12}^{u}}}{{Y_{22}^{u}}}} \right|,\;\\
\theta^{\rm CKM}_{23}
\approx\frac{{{v_2}}}{{{v_3}}}\left| {\frac{{Y_{23}^{d}}}{{Y_{33}^{d}}} - \frac{{Y_{23}^{u}}}{{Y_{33}^{u}}}} \right|,\;\\
\theta^{\rm CKM}_{13}
\approx\frac{{{v_1}}}{{{v_3}}}\left| {\frac{{Y_{13}^{d}}}{{Y_{33}^{d}}} - \frac{{Y_{13}^{u}}}{{Y_{33}^{u}}}} - \frac{{Y_{12}^{u}}}{{Y_{22}^{u}}}\left(\frac{{Y_{23}^{d}}}{{Y_{33}^{d}}}-\frac{{Y_{23}^{u}}}{{Y_{33}^{u}}}\right) \right| .
\end{array}
\end{equation}

Using the Wolfenstein parametrization,
\[{V_{{\rm{CKM}}}} = \left( {\begin{array}{*{20}{c}}
{1 - {\textstyle{{{\lambda ^2}} \over 2}}}&\lambda &{A{\lambda ^3}(\rho  - i\eta )}\\
{ - \lambda }&{1 - {\textstyle{{{\lambda ^2}} \over 2}}}&{A{\lambda ^2}}\\
{A{\lambda ^3}(1 - \rho  - i\eta )}&{ - A{\lambda ^2}}&1
\end{array}} \right)\]
where $\lambda$, $A$, $\eta$ and $\rho$ are the
Wolfenstein parameters,
we can infer the following relations among the off diagonal Yukawa couplings and the CKM elements
\begin{equation}
\begin{array}{c}
\lambda \approx\frac{{{v_1}}}{{{v_2}}}\left| {\frac{{Y_{12}^{d}}}{{Y_{22}^{d}}} - \frac{{Y_{12}^{u}}}{{Y_{22}^{u}}}} \right|,\;\\
A{\lambda ^2}\approx\frac{{{v_2}}}{{{v_3}}}\left| {\frac{{Y_{23}^{d}}}{{Y_{33}^{d}}} - \frac{{Y_{23}^{u}}}{{Y_{33}^{u}}}} \right|,\;\\
A{\lambda ^3}(\rho  - i\eta )\approx\frac{{{v_1}}}{{{v_3}}}\left[ {\frac{{Y_{13}^{d}}}{{Y_{33}^{d}}} - \frac{{Y_{13}^{u}}}{{Y_{33}^{u}}}} - \frac{{Y_{12}^{u}}}{{Y_{22}^{u}}}\left(\frac{{Y_{23}^{d}}}{{Y_{33}^{d}}}-\frac{{Y_{23}^{u}}}{{Y_{33}^{u}}}\right)\right],
\end{array}
\label{Wolfenstein}
\end{equation}
In terms of real and imaginary parts this means
that out of our six complex parameters, three real parameters and three complex phase are known from the requirement that the observed CKM matrix is recovered. However, three real numbers and three complex phase are not-determined and thus free parameters of our model with phenomenological consequences.
However, if we assume as limiting cases that the CKM matrix is only generated in the up or in the down sector, all the mass matrix elements are fixed in terms of physical quantities. 

Assuming that all CKM mixing arises from the down sector, the down-type mass matrix is given approximately in terms of down-type quark masses and CKM mixing matrix elements as  
\begin{equation}
M^d\approx 
\begin{pmatrix}
m_d& m_sV_{us} & m_bV_{ub}\\
0 & m_s & m_bV_{cb}\\
0 & 0 & m_b
\end{pmatrix}.
\label{eq:Md_limit}
\end{equation}
By comparing to Eq.~\eqref{eq:Mu-U1p} and assuming $Y^d_{ij}\lesssim 1$ leads to a stronger lower limit on the vev $v_1$ than in Eq.~\eqref{vev_limits_1},
\begin{align}
    &v_1\gtrsim \sqrt{2}m_sV_{us}\gtrsim 30 \ {\rm MeV}, \\ 
{\rm and} \ \ \ \ \ \ \ \      &v_1\gtrsim \sqrt{2}m_b|V_{ub}|\gtrsim 20 \ {\rm MeV}
    \label{vev_limits_2} 
\end{align}
while $v_2\gtrsim \sqrt{2}m_bV_{cb}$ is automatically satisfied by the previous limit 
$v_2\gtrsim 2 \ {\rm GeV}$
coming from the charm quark mass.

On the other hand, assuming that all CKM mixing arises from the up sector, i.e.\ $U^u_L\approx V_{\rm CKM}^\dagger$, the up-type mass matrix is given approximately in terms of up-type quark masses and CKM mixing matrix elements as  
\begin{equation}
M^u\approx 
\begin{pmatrix}
m_u& m_cV_{cd}^* & m_tV_{td}^*\\
0 & m_c & m_tV_{ts}^*\\
0 & 0 & m_t
\end{pmatrix}.
\label{eq:Mu_limit}
\end{equation}
By comparing to Eq.~\eqref{eq:Mu-U1p} and assuming $Y^u_{ij}\lesssim 1$ leads to yet stronger lower limits on both vevs $v_1$ and $v_2$,
\begin{align}
      v_1\gtrsim \sqrt{2}m_t|V_{td}|\gtrsim 2 \ {\rm GeV},\\
      v_2\gtrsim \sqrt{2}m_t|V_{ts}|\gtrsim 10 \ {\rm GeV},
    \label{vev_limits_3}
\end{align}
where the first limit is stronger than that due to $v_1\gtrsim \sqrt{2}m_c|V_{cd}|$.

\subsection{The Lepton Sector of the Model}

The obvious generalisation of the quark sector doublet charge assignments in Eq.~\eqref{quarkdoublets}
to the lepton doublets $L_i$ implies the bilinear invariants 
$(\tilde{\Phi}^{\dagger}_i L_i)$, for each family $i=1,2,3$, and hence a neutrino mass matrix arising from the Weinberg operators which would be symmetric and hierarchical, given the vev hierarchy in Eq.~\eqref{eq:vevhierarchy}. {This implies small mixing in the lepton sector.}

The experimentally observed large lepton mixing suggests that the lepton doublets $L_i$ should be neutral under the $U(1)_X$ symmetry
carrying zero charge $[0]$. Then the lepton doublets will couple democratically to the third Higgs doublet $\Phi_3$, which also has zero  $[0]$ $U(1)_X$ charge, with the invariant bilinears being 
$(\tilde{\Phi}^{\dagger}_3 L_i)$, which is allowed for any $i$.
The dominant {contributions to the} Weinberg operator are then
\begin{equation}
-\mathcal{L}^{\rm eff}_{\nu} =\frac{\omega_{ij}}{2M_N}
(L_i^T\tilde{\Phi}^{\ast}_3 )
(\tilde{\Phi}^{\dagger}_3 L_j)
 \rightarrow \frac{1}{2}m^{\nu \dagger}_{ij}  \overline{\nu^c_{Li}}\nu_{Lj} \label{Weinberg}
\end{equation}
where $\omega_{ij}$ are symmetric under interchange of the two indices, but otherwise arbitrary complex coefficients, which may be order unity, while $M_N$ sets the scale of the operator. 
This will result in non-hierarchical but very small neutrino masses and large lepton mixing, given by the light neutrino Majorana mass matrix,
\begin{equation}
    m^{\nu \dagger}_{ij} = \omega_{ij}\frac{v^2}{2M_N} . \label{mnudag}
\end{equation}
The ultraviolet completion of the above Weinberg operator may be achieved, in the type I seesaw mechanism, by introducing right-handed neutrinos which
are also assigned zero charges, $[0]$, 
so that their heavy Majorana mass masses $\overline{\nu_{Ri}^c}M_N^{ij} \nu_{Rj}$
form a general 
$3\times 3$ matrix with an overall mass scale $M_N$ and 
only the third Higgs doublet $\tilde \Phi_3$ (which also carries zero charge $[0]$)
is allowed to couple to neutrinos
via Yukawa couplings $\overline{L}_i\,Y^{\nu}_{ij}\,\tilde \Phi_3\,\nu_R^j$. After integrating out the heavy right-handed neutrinos, we arrive at exactly the Weinberg operators of the form in Eq.~\eqref{Weinberg}.

\begin{figure}[t]
    \centering
    \includegraphics[width=0.5\textwidth]{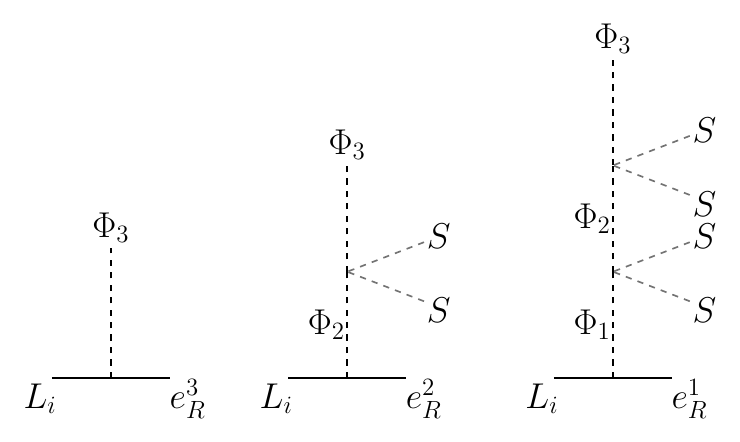}
    \caption{Diagrammatic origin of the charged lepton Yukawa matrix, when the scalar singlet $S$ is replaced by its vev in the effective theory, in the model where the right-handed charged leptons carry family charge.}
    \label{fig:yukawa_lepton_diagram}
\end{figure}

The lepton sector, then, consists of three families of left-handed doublets and
right-handed singlets labelled by a family index $i=1,2,3$,
\begin{equation}
L_L^i \sim (\mathbf{2},-\tfrac12),\ \
e_R^i \sim (\mathbf{1},-1).
\end{equation}
The first and second family right-handed charged lepton doublets
transform under the
{\it same} non-invertible horizontal $U(1)_X$ symmetry
introduced for the scalar and quark sector and
are distinguished by integer charges,
\begin{equation}
   Q_X(e_R^1)=[2],\ Q_X(e_R^2)=[1],\ Q_X(e_R^3)=[0], 
   \label{eRcharges}
\end{equation}
while the left-handed lepton doublets do not carry any charges,
\begin{equation}
Q_X(L_L^i)=[0]\ .
\label{Lcharges}
\end{equation}
These assignments are chosen so that only $\Phi_3$ may couple to the third right-handed charged lepton family at renormalisable level, while $\Phi_2$ couples only to the second right-handed charged lepton family and $\Phi_1$ couples only to the first right-handed charged lepton family, while the lepton doublets $L_L^i$ appear democratically in the Weinberg operators in Eq.~\eqref{Weinberg}, since $\Phi_3$ also carries zero $U(1)_X$ charge. In the FN picture, this leads to a charged lepton Yukawa matrix governed by Fig.~\ref{fig:yukawa_lepton_diagram}.

The resulting charged lepton Yukawa Lagrangian is then
\begin{equation}
\begin{array}{cc}
-\mathcal{L}_e =
\,\overline{L}_i\,Y^{e}_{i1}\,\Phi_1\,e_R^1
\,+\overline{L}_i\,Y^{e}_{i2}\,\Phi_2\,e_R^2 \\
\,+\overline{L}_i\,Y^{e}_{i3}\,\Phi_3\,e_R^3
+ \text{h.c.}\,,
\label{eq:lep}
\end{array}
\end{equation}
which, after lepton doublet rotations, allows us to go to a basis with a lower triangular matrix of couplings,
\begin{equation}
-\mathcal{L}_{e} =
 \!\!\left( \!\!{\begin{array}{*{1}{c}}
{{\overline{L}_1}}\\
\begin{array}{l}
{\overline{L}_2}\\
{\overline{L}_3}
\end{array}
\end{array}}  \!\!\right)^T
\begin{pmatrix}
\Phi_1\,Y^{e}_{11} & 0 & 0 \\
\Phi_1\,Y^{e}_{21} & \Phi_2\,Y^{e}_{22} & 0 \\
\Phi_1\,Y^{e}_{31} & \Phi_2\,Y^{e}_{32} & \Phi_3\,Y^{e}_{33}
\end{pmatrix}
\!\!\left( \!\!{\begin{array}{*{25}{c}}
{{e_R^1}}\\
\begin{array}{l}
{e_R^2}\\
{e_R^3}
\end{array}
\end{array}}  \!\!\right)
\label{eq:MPhi_e}
\end{equation}
which has a transposed structure as compared to the down-type operators in Eq.~\eqref{eq:MPhiq0}. In the effective Higgs vev picture, the charged lepton mass matrix is then
 \begin{equation}
M^e =\frac{1}{\sqrt{2}}
\begin{pmatrix}
v_1\,Y^{e}_{11} & 0 & 0 \\
v_1\,Y^{e}_{21} & v_2\,Y^{e}_{22} & 0 \\
v_1\,Y^{e}_{31} & v_2\,Y^{e}_{32} & v_3\,Y^{e}_{33}
\end{pmatrix}.
\label{eq:Me}
\end{equation}

The charged lepton mass matrix in Eq.~\eqref{eq:Me} is similar to the transpose of the quark mass matrices in Eq.~\eqref{eq:Mu-U1p}. In particular, there will be negligible left-handed charged lepton mixing, and the charged lepton masses will be hierarchical and of similar magnitude to the down-type quark masses, depending on the independent charged-lepton Yukawa couplings. The flavour-changing processes involving charged leptons may then be derived from Eq.~\eqref{eq:MPhi_e}.

Below the electroweak symmetry breaking scale, the lepton mass sector 
resulting from the Weinberg operator in Eq.~\eqref{Weinberg}, and the charged lepton couplings in Eq.~\eqref{eq:MPhi_e} is,
\begin{equation}
	{\cal L}^{\rm lepton}_{\rm mass}  = 
	-\overline e_{Li} M^e_{ij }e_{Rj}  
	-\frac{1}{2}\overline{\nu_{Li}}m^{\nu}_{ij} \nu^c_{Lj} 
	+ {H.c.}\,.
\label{lepton}
\end{equation}
Note that the neutrino mass matrix in Eq.~\eqref{lepton} is the Hermitian conjugate of the one in 
Eq.~\eqref{mnudag}. 
The lepton mass matrices are diagonalised, like in the quark sector, by bi-unitary transformations, 
\begin{eqnarray}
U_{e_L}M^e V_{e_R}^{\dagger}=
M^e_{\rm diag},  \ \ \ \ 
U_{{\nu}_L}m^{\nu}U_{{\nu}_L}^{T}=m^{\nu}_{\rm diag}.
\label{diagonalisation}
\end{eqnarray}
The Pontecorvo-Maki-Nakagawa-Sakata (PMNS)~\cite{Maki:1962mu} matrix is,
\begin{equation}
\label{enu}
V_{\rm PMNS}=U_{e_L}U_{{\nu}_{L}}^{\dagger}\approx U_{{\nu}_{L}}^{\dagger},
\end{equation}
where left-handed charged-lepton mixing is very suppressed due to the lower triangular structure of the mass matrix in Eq.~\eqref{eq:Me}, meaning that its structure arises mostly from the Weinberg operator.

\begin{figure}[t]
    \centering
    \includegraphics[width=0.5\textwidth]{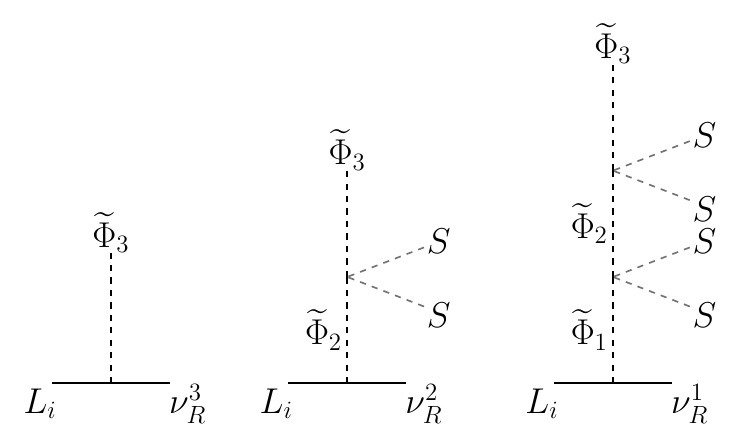}
    \caption{Diagrammatic origin of the neutrino Yukawa matrix, when the scalar singlet $S$ is replaced by its vev in the effective theory, in the model where the right-handed neutrinos carry family charge.}
    \label{fig:yukawa_neutrino_diagram}
\end{figure}

The ultraviolet completion of the Weinberg operator may alternatively be achieved in other more interesting ways. For example, suppose we introduce three right-handed neutrinos which transform like the right-handed charged leptons
under same the non-invertible horizontal $U(1)_X$ symmetry introduced previously,
and are distinguished by integer charges,
\footnote{This is consistent with a left-right extension of the SM gauge group to $SU(2)_L\times SU(2)_R\times U(1)_{B-L}$, even though the quarks are treated differently under the family symmetry so it is not strictly left-right symmetric.}
\begin{equation}
   Q_X(\nu_R^1)=[2],\ Q_X(\nu_R^2)=[1],\ Q_X(\nu_R^3)=[0]. 
   \label{nuRcharges}
\end{equation}
This leads to the FN diagrams in Fig.~\ref{fig:yukawa_neutrino_diagram} which are responsible for the neutrino Yukawa matrix.

The renormalisable neutrino Lagrangian is
\begin{align}
- \mathcal{L}_{\nu}  & =
\,\overline{L}_i\,Y^{\nu}_{i1}\,\tilde \Phi_1\,\nu_R^1
\,+\overline{L}_i\,Y^{\nu}_{i2}\,\tilde \Phi_2\,\nu_R^2 
+\overline{L}_i\,Y^{\nu}_{i3}\,\tilde \Phi_3\,\nu_R^3 \nonumber \\
& + \frac{1}{2}\overline{\nu_{R1}^c}M_{N1} \nu_{R1}
+ \frac{1}{2}\overline{\nu_{R2}^c}M_{N2} \nu_{R2} 
\nonumber \\
& + \frac{1}{2}\overline{\nu_{R3}^c}M_{N3} \nu_{R3} 
 +\text{H.c.}
 \label{eq:nu}
\end{align}
Since we have already used up the lepton doublet rotations, in going to a basis with a lower triangular matrix of charged lepton couplings in Eq.~\eqref{eq:MPhi_e}, we have the neutrino couplings in this basis,
\begin{equation}
-\mathcal{L}_{\nu} =
 \!\!\left( \!\!{\begin{array}{*{1}{c}}
{{\overline{L}_1}}\\
\begin{array}{l}
{\overline{L}_2}\\
{\overline{L}_3}
\end{array}
\end{array}}  \!\!\right)^T
\begin{pmatrix}
\tilde \Phi_1\,Y^{\nu}_{11} & \tilde \Phi_2\,Y^{\nu}_{12}  
& \tilde \Phi_3\,Y^{\nu}_{13}  \\
\tilde \Phi_1\,Y^{\nu}_{21} & \tilde \Phi_2\,Y^{\nu}_{22} & 
\tilde \Phi_3\,Y^{\nu}_{23} \\
\tilde \Phi_1\,Y^{\nu}_{31} & \tilde \Phi_2\,Y^{\nu}_{32} & \tilde \Phi_3\,Y^{\nu}_{33}
\end{pmatrix}
\!\!\left( \!\!{\begin{array}{*{25}{c}}
{{\nu_R^1}}\\
\begin{array}{l}
{\nu_R^2}\\
{\nu_R^3}
\end{array}
\end{array}}  \!\!\right)
\label{eq:MPhi_nu}
\end{equation}
leading to large left-handed neutrino mixing. The right-handed neutrinos have heavy diagonal Majorana masses in Eq.~\eqref{eq:nu} due to the $U(1)_X$ fusion rules. After integrating out the heavy right-handed neutrinos we find the effective Weinberg operators,
\begin{align}
    -\mathcal{L}^{\rm eff}_{\nu}& =\frac{Y^{\nu}_{i1}Y^{\nu}_{j1}}{2M_{N1}}
(L_i^T\tilde{\Phi}^{\ast}_1 )
(\tilde{\Phi}^{\dagger}_1 L_j)\nonumber \\
& +\frac{Y^{\nu}_{i2}Y^{\nu}_{j2}}{2M_{N2}}
(L_i^T\tilde{\Phi}^{\ast}_2 )
(\tilde{\Phi}^{\dagger}_2 L_j) \nonumber \\
& +\frac{Y^{\nu}_{i3}Y^{\nu}_{j3}}{2M_{N3}}
(L_i^T\tilde{\Phi}^{\ast}_3 )
(\tilde{\Phi}^{\dagger}_3 L_j) .
\label{Weinberg2}
\end{align}
An acceptable pattern of neutrino mixing with a normal hierarchy 
{$m_3>m_2>m_1$} can then be obtained by assuming that one of the right-handed neutrinos (say the third one with mass $M_{N3}$) gives the dominant contribution to the effective operators, and is mainly responsible for the third neutrino mass, $m_3$, and atmospheric mixing, while the second one (with mass $M_{N2}$) gives a subdominant contribution and is mainly responsible for the lighter neutrino mass, $m_2$, and solar mixing, while the first one (with mass $M_{N1}$) gives the smallest contribution and is responsible for the lightest physical neutrino mass, $m_1$, as in sequential dominance~\cite{King:1998jw,King:1999mb,King:2002nf} (for a recent review see e.g.~\cite{King:2025eqv}). If the neutrino Yukawa couplings are of order unity, this implies that the right-handed neutrino masses are given by
\begin{align}
    M_{N3} & \sim \frac{v_3^2}{m_3}\sim 10^{15}\ {\rm GeV}, \nonumber \\
    \frac{M_{N3}}{M_{N2}} & \sim \frac{v_3^2m_2}{v_2^2m_3}\sim
    \frac{1}{5}\tan^2 \beta_{23} \nonumber \\
    \frac{M_{N3}}{M_{N1}} & \sim \frac{v_3^2m_1}{v_1^2m_3}\sim
    \frac{m_1}{m_3}\tan^2 \beta_{13},
    \label{Mi}
\end{align}
where $m_i$ are the light effective Majorana neutrino masses
which enter neutrino oscillations.
These are extremely hierarchical right-handed neutrino masses, due to the large vev ratios, and the lightest right-handed neutrino could for example be 
around $10^6$ GeV, with order unity Yukawa couplings.

If we had assumed, similar to the lepton assignments in Eqs.~\eqref{eRcharges} and~\eqref{Lcharges},
that the three quark doublets $Q_{1,2,3}$ had zero charges $[0]$, while the right-handed quarks $q_R^{1,2,3}$ carry non-invertible charges $[2],[1],[0]$, respectively, 
then this would lead to quark couplings as for the neutrinos
in Eq.~\eqref{eq:MPhi_nu} and hence 
quark matrices (for $q=u,d$), 
\begin{align}
    M^q = \begin{pmatrix}
v_1\,Y^{q}_{11} & v_2\,Y^{q}_{12}  & v_3\,Y^{q}_{13} \\
v_1\,Y^{q}_{21} & v_2\,Y^{q}_{22} & v_3\,Y^{q}_{23} \\
v_1\,Y^{q}_{31} & v_2\,Y^{q}_{32} & v_3\,Y^{q}_{33}
\end{pmatrix}.
\end{align}
As in the lepton model above, the up-type and down-type mass matrices cannot both simultaneously be put into the lower triangular form as for the charged leptons in Eq.~\eqref{eq:Me} since the up and down Yukawa couplings are independent. Such quark mass matrices then would have large left-handed mixing angles in either the up or the down sectors, or generically both, depending on the choice of basis. Small physical quark mixing angles would then rely on fine-tuning of Yukawa couplings. 
The empirical observation that the quarks have small CKM mixing, 
while the leptons have large PMNS mixing, therefore acts as a guide to assigning the charges the way we have done.

\section{Mass Spectrum and Couplings of the Effective S3HDM
%below the Singlet Scale
}
\label{sec:massspectrum}

\subsection{Electroweak Symmetry Breaking}

The three Higgs doublet fields $\Phi_j$ acquire vevs in their neutral components, and we can decompose them in the usual way
\begin{equation}
    \Phi_j=
    \begin{pmatrix}
    \phi^{+}_j \\ \frac{1}{\sqrt{2}} \left( v_j+\rho_j+i \eta_j \right)
    \end{pmatrix}\,.
    \label{PhiDecomposition}
\end{equation}
We shall assume a CP-conserving Higgs potential.
The three vevs $v_j$ can be made real and satisfy
\begin{equation}
    v_{\text{SM}}^{2} \equiv v^2 = v_1^2 + v_2^2 + v_3^2 \simeq v_3^2 \simeq (246~\text{GeV})^{2} \,.
\end{equation}
There are 12 real fields. Three become Goldstones $G^0,G^{\pm}$, leaving 9 physical states: two charged pairs $H^\pm_{1,2}$, three CP-even scalars $h,H_1,H_2$ and two CP-odd scalars $A_1,A_2$.

In general 3HDMs the basis changes that keep the parameters real are the orthogonal rotations $\Phi\to O\Phi$ with $O\in O(3)$.
In the present model, there are two bases that are singled out: the interaction basis in which the Higgs doublets have well-defined $U(1)_X$ charges; and the Higgs basis in which only the third doublet has a vev.
Starting from the interaction basis, the Higgs basis is obtained by a specific orthogonal rotation involving only two rotation angles as follows,
\begin{align}
R_{13}R_{23} 
    \begin{pmatrix}
v_1 \\
v_2 \\
    v_3
    \end{pmatrix} 
    =
       \begin{pmatrix}
0 \\
0 \\
v
    \end{pmatrix} 
    \label{eq:RHiggs0}
\end{align}
where $R_{13}R_{23}$ is given by the matrix product 
\begin{align}
    \begin{pmatrix}
    \sin{\beta_{13}} & 0 & -\cos{\beta_{13}} \\
    0 & 1 & 0\\
    \cos{\beta_{13}} & 0 & \sin{\beta_{13}}
    \end{pmatrix}\begin{pmatrix}
    1 & 0 & 0\\
    0 & \sin\beta_{23} & -\cos\beta_{23}\\
    0 & \cos\beta_{23} & \sin\beta_{23}
    \end{pmatrix} .
    \label{eq:RHiggs}
\end{align}
These are the same rotations as 
we encountered before in Eq.~\eqref{3R}, 
with the angles related by 
\begin{equation}
  \beta_{ij}=\tfrac{\pi}{2}-\theta_{ij}, \ \ 
 \tan\beta_{ij}=\cot\theta_{ij}.
 \label{betatheta}
\end{equation}
Hence we find that the angles are given by~\cite{Altmannshofer:2025pjj} 
\begin{equation}
    \tan\beta_{13} = \frac{\sqrt{v_2^2+v_3^2}}{v_1} 
    \approx \frac{v_3}{v_1}~,~~~
    \tan\beta_{23}= \frac{v_3}{v_2}~,
    \label{beta}
\end{equation}
enabling us to trade in $v_1$, $v_2$, $v_3$ for $v$, $\tan{\beta_{13}}$, $\tan{\beta_{23}}$.

The effective potential we shall consider is 
\begin{equation}
V=V_{M^2}+V_{4,\Phi\Phi}
\end{equation}
where $V_{4,\Phi\Phi}$ is given in Eq.~\eqref{V4}
and the bilinear mass terms $V_{M^2}$ are in Eq.~\eqref{massterms} (with $S$ already integrated out). It is convenient to define the symmetric combinations
\begin{align}
& \tilde\lambda_{12}\equiv\lambda_{12}+\lambda'_{12},\qquad
\tilde\lambda_{23}\equiv\lambda_{23}+\lambda'_{23},\nonumber \\
& \tilde\lambda_{13}\equiv\lambda_{13}+\lambda'_{13}.
\end{align}

%Evaluated on the vacuum ($\Phi_i^\dagger\Phi_j\to v_iv_j/2$),
%\begin{align}
%V(v_1,v_2,v_3) =&\ \tfrac12\big(M_1^2v_1^2+M_2^2v_2^2+M_3^2v_3^2\big)
%\\
%&- m_{12}^2v_1v_2 - m_{23}^2v_2v_3 \nonumber\\
%&+\tfrac14\big(\lambda_1v_1^4+\lambda_2v_2^4+\lambda_3v_3^4\big)
%\\
%& +\tfrac14\tilde\lambda_{12}v_1^2v_2^2+\tfrac14\tilde\lambda_{23}v_2^2v_3^2+\tfrac14\tilde\lambda_{13}v_1^2v_3^2 \nonumber\\
%&+\tfrac12\lambda_{1232}\,v_1v_2^2v_3\, .
%\end{align}

Setting $\partial V/\partial \rho_i|_{\rho_i=0}=0$ gives the three tadpole equations,
\begin{align}
&M_1^2v_1 - m_{12}^2v_2 + \tfrac12\lambda_1v_1^3 \nonumber\\
&+\tfrac12\tilde\lambda_{12}v_1v_2^2+\tfrac12\tilde\lambda_{13}v_1v_3^2+\tfrac12\lambda_{1232}v_2^2v_3 =0, \\
&M_2^2v_2 - m_{12}^2v_1 - m_{23}^2v_3 + \tfrac12\lambda_2v_2^3 \nonumber\\
&+\tfrac12\tilde\lambda_{12}v_1^2v_2+\tfrac12\tilde\lambda_{23}v_2v_3^2+\lambda_{1232}v_1v_2v_3 =0,\\
&M_3^2v_3 - m_{23}^2v_2 + \tfrac12\lambda_3v_3^3+\nonumber\\
&\tfrac12\tilde\lambda_{23}v_2^2v_3+\tfrac12\tilde\lambda_{13}v_1^2v_3+\tfrac12\lambda_{1232}v_1v_2^2 =0.
\end{align}
This can be used to fix $M_i^2$ in terms of the vevs and the quartic couplings. To leading order in the hierarchy $v_3\gg v_2\gg v_1$ and in $v^2/M_{1,2}^2$ they give $M_3^2\simeq -\tfrac12\lambda_3v_3^2$, $v_2\simeq m_{23}^2v_3/M_2^2$ and $v_1\simeq m_{12}^2v_2/M_1^2$, in agreement with Eqs.~\eqref{eq:vevphi} and~\eqref{FN}.

\subsection{Scalar Mass Matrices}

In what follows, we will make the simplifying assumption that the Higgs potential respects $CP$, i.e.~$\text{Im}(m_{12}^2) = \text{Im}(m_{23}^2) = \text{Im}(\lambda_{1232}) =0$. In the absence of $CP$-violation, our 3HDM case, after SSB, has 3 neutral CP-even Higgs mass eigenstates ($h$, $H_1$, $H_2$), 2 neutral CP-odd Higgs mass eigenstates ($A_1$, $A_2$), and 2 pairs of charged Higgs mass eigenstates ($H^\pm_1$, $H^{\pm}_2$). 

For example, the charged Higgs mass squared matrix defined by writing 
$V\supset (\hat{m}^{2}_{\phi^\pm})_{ij}\,\phi_i^+\phi_j^-$, may be obtained by direct differentiation,
\begin{align}
&(\hat{m}^{2}_{\phi^\pm})_{11}=    M_1^2+\tfrac12(\lambda_1v_1^2+\lambda_{13}v_3^2+\lambda_{12}v_2^2)\\
&(\hat{m}^{2}_{\phi^\pm})_{12}=
-m_{12}^2+\tfrac12\lambda'_{12}v_1v_2+\tfrac12\lambda_{1232}v_2v_3\\
&(\hat{m}^{2}_{\phi^\pm})_{13}= \tfrac12\lambda'_{13}v_1v_3 \\
&(\hat{m}^{2}_{\phi^\pm})_{22}=  M_2^2+\tfrac12(\lambda_2v_2^2+\lambda_{23}v_3^2+\lambda_{12}v_1^2) \\
&(\hat{m}^{2}_{\phi^\pm})_{23}=  -m_{23}^2+\tfrac12\lambda'_{23}v_2v_3+\tfrac12\lambda_{1232}v_1v_2 \\
&(\hat{m}^{2}_{\phi^\pm})_{33}= M_3^2+\tfrac12(\lambda_3v_3^2+\lambda_{13}v_1^2+\lambda_{23}v_2^2)  
\end{align}
and $(\hat{m}^{2}_{\phi^\pm})_{ji}=(\hat{m}^{2}_{\phi^\pm})_{ij}$ (symmetric matrix).
The above results agree with Eq.~\eqref{Phimass2} for the Higgs doublet mass squared matrix in the approximation that the quartic couplings involving the squared vevs are neglected.
For example, for the $(2,3)$ element, $v_2v_3 \approx (v_3^2/M_2^2)m^2_{23}$ may be neglected compared to $m^2_{23}$ to an accuracy of better than $1\%$.
It is in fact an excellent approximation to ignore the quartic couplings for all elements except the $(3,3)$ element, 
where the $\lambda_3$ term is necessary for EWSB. However, in the phenomenological treatment later we shall retain all the quartic terms.

Gauge invariance guarantees $(\hat{m}^{2}_{\phi^\pm})\,(v_1,v_2,v_3)^T=0$; the massless combination
\begin{equation}
G^\pm=\frac{v_1\phi_1^\pm+v_2\phi_2^\pm+v_3\phi_3^\pm}{v}
\end{equation}
is eaten by $W^\pm$, leaving two physical charged Higgs bosons $H_1^\pm,H_2^\pm$ from diagonalising $\hat{m}^{2}_{\phi^\pm}$ on the plane orthogonal to $(v_1,v_2,v_3)$.

From the above discussion of the charged Higgs sector, it is clear that the two physical charged Higgs mass eigenstates are approximately given by 
$m^2_{H_{1,2}^{\pm}}\approx M_{1,2}^2$ since $M_{1,2}^2\gg v_i^2$.
A similar analysis shows that the same is true for the two heavier CP-odd and CP-even Higgs mass eigenstates, leading to 
\begin{align}
m^2_{H_{1}^{\pm}}\approx 
m^2_{H_{1}}\approx 
m^2_{A_{1}}\approx 
M_{1}^2 \nonumber \\
m^2_{H_{2}^{\pm}}\approx 
m^2_{H_{2}}\approx 
m^2_{A_{2}}\approx 
M_{2}^2
\label{approx_deg}
\end{align}
to an accuracy of better than $1\%$.

The scalar mass squared matrices for the other sectors are similarly obtained by taking second derivatives of the potential.
Furthermore, the minimisation conditions may be used to eliminate the $M_i^2$. 
For the three $CP$-odd scalars $\eta_j$, contained in the complex Higgs doublet fields in Eq.~\eqref{PhiDecomposition}, 
we find, in the basis $(\eta_1, \eta_2, \eta_3)$,
\begin{widetext}
\begin{equation}
    \hat{m}^{2}_{\eta}=
\left(
\begin{array}{ccc}
 -\frac{v_2 \left(v_2 v_3 \lambda_{1232}-2 m^2_{12}\right)}{2 v_1} & v_2 v_3
   \lambda_{1232}-m^2_{12} & -\frac{1}{2} v_2^2 \lambda_{1232} \\
 v_2 v_3 \lambda_{1232}-m^2_{12} & \frac{v_1 \left(m^2_{12}-2 v_2 v_3 \lambda_{1232}\right)+v_3 m^2_{23}}{v_2} & v_1 v_2 \lambda_{1232}-m^2_{23} \\
 -\frac{1}{2} v_2^2 \lambda_{1232} & v_1 v_2 \lambda_{1232}-m^2_{23} &
   -\frac{v_2 \left(v_1 v_2 \lambda_{1232}-2 m^2_{23}\right)}{2 v_3} 
\end{array}
\right)
\label{m2eta}
\end{equation}
Note the large and dominant $(1,1)$ and 
$(2,2)$ elements in Eq.~\eqref{m2eta} due to the vev hierarchy 
$v_1^2\ll v_2^2\ll v_3^2$ in Eq.~\eqref{eq:vevhierarchy}.
Also Eq.~\eqref{m2eta}
is independent of the quartic interactions except for $\lambda_{1232}$.

For the $CP$-even scalars $\rho_j$, and the 
charged scalars $\phi^{\pm}_j$,
contained in the complex Higgs doublet fields in Eq.~\eqref{PhiDecomposition}, we find the
mass squared matrices,
\footnote{The CP-even mass matrix differs from the CP-odd mass matrix only by small corrections of order the squared vevs $v_i^2$.
However for the $(3,3)$ element of the CP-even mass matrix
the term $\lambda_3v_3^2$ is very important since the SM-like Higgs 
$h=H_3$ vev is given by $M_3^2\simeq -\tfrac12\lambda_3v_3^2$.}
\begin{eqnarray}
\label{CPevenMM}
    \hat{m}^{2}_{\rho} &=&
    \hat{m}^{2}_{\eta} + \left(
\begin{array}{ccc}
 v_1^2 \lambda _{1} & v_1 v_2 \left(\lambda _{12}+\lambda
   _{12}^\prime\right) & v_2^2 \lambda_{1232}+v_1 v_3 \left(\lambda
   _{13}+\lambda _{13}^\prime\right) \\
 v_1 v_2 \left(\lambda _{12}+\lambda _{12}^\prime\right) & v_2^2 \lambda
   _{2}+2 v_1 v_3 \lambda_{1232} & v_2 v_3 \left(\lambda
   _{23}+\lambda _{23}^\prime\right) \\
 v_2^2 \lambda_{1232}+v_1 v_3 \left(\lambda _{13}+\lambda _{13}^\prime\right)
   & v_2 v_3 \left(\lambda _{23}+\lambda _{23}^\prime\right) & v_3^2 \lambda
   _{3} \\
\end{array}
\right)\\
    \hat{m}^{2}_{\phi^\pm} &=&  \hat{m}^{2}_{\eta}+ \left(
\begin{array}{ccc}
 -\frac{1}{2} \left(v_2^2 \lambda _{12}^\prime+v_3^2 \lambda _{13}^\prime\right) & \frac{1}{2} v_2 \left(v_1 \lambda _{12}^\prime-v_3 \lambda _{1232}\right) & \frac{1}{2} \left(v_2^2 \lambda _{1232}+v_1 v_3 \lambda _{13}^\prime\right) \\
 \frac{1}{2} v_2 \left(v_1 \lambda _{12}^\prime-v_3 \lambda _{1232}\right) & -\frac{1}{2} v_1^2 \lambda _{12}^\prime+v_1 v_3 \lambda _{1232}-\frac{1}{2} v_3^2 \lambda _{23}^\prime & \frac{1}{2} v_2 \left(v_3 \lambda _{23}^\prime-v_1 \lambda _{1232}\right) \\
 \frac{1}{2} \left(v_2^2 \lambda _{1232}+v_1 v_3 \lambda _{13}^\prime\right) & \frac{1}{2} v_2 \left(v_3 \lambda _{23}^\prime-v_1 \lambda _{1232}\right) & -\frac{1}{2} \left(v_1^2 \lambda _{13}^\prime+v_2^2 \lambda _{23}^\prime\right) \\
\end{array}
\right)\nonumber
\end{eqnarray}
We rotate into the physical Higgs mass-eigenstate basis through orthogonal, 3-parameter rotations for each of the three Higgs sectors,
in the same convention 
$O M^2 O^T = M^2_\mathrm{diag}$
as in Eq.~\eqref{OMOT},
\begin{eqnarray}
 \label{eq:higgs_rotations}
\vec A=    \begin{pmatrix}
    A_1 \\ A_2 \\ G^0
    \end{pmatrix} = O_{A}
    \begin{pmatrix}
    \eta_1 \\ \eta_2 \\ \eta_3
    \end{pmatrix},\;\;\;\;
  \vec H^\pm = \begin{pmatrix}
    H^{\pm}_1 \\ H^{\pm}_2 \\ G^{\pm}
    \end{pmatrix} = O_{\pm}
    \begin{pmatrix}
    \phi_{1}^{\pm} \\
    \phi_{2}^{\pm} \\    
    \phi_{3}^{\pm}
    \end{pmatrix},\;\;\;\;
 \vec H=    \begin{pmatrix}
    H_1 \\ H_2 \\ H_3
    \end{pmatrix} =   \begin{pmatrix}
    H_1 \\ H_2 \\ h
    \end{pmatrix} = O_{H}
    \begin{pmatrix}
    \rho_1 \\
    \rho_2 \\    
    \rho_3
    \end{pmatrix} 
    \label{Scalarotations}
\end{eqnarray}
The diagonalization matrices $O_A$, $O_\pm$, and $O_H$ can be parameterized as products of three rotation matrices. We find for the pseudoscalar and charged Higgs sectors
%\begin{widetext}
\begin{align}
O_A &= \begin{pmatrix}  \label{eq:OA}
    \cos\gamma & -\sin\gamma & 0\\
    \sin\gamma & \cos\gamma & 0\\
    0 & 0 & 1
    \end{pmatrix}\begin{pmatrix}
    \sin{\beta_{13}} & 0 & -\cos{\beta_{13}} \\
    0 & 1 & 0\\
    \cos{\beta_{13}} & 0 & \sin{\beta_{13}}
    \end{pmatrix}\begin{pmatrix}
    1 & 0 & 0\\
    0 & \sin\beta_{23} & -\cos\beta_{23}\\
    0 & \cos\beta_{23} & \sin\beta_{23}
    \end{pmatrix} ~,
    \\ \label{eq:Opm}
    O_\pm &= \begin{pmatrix}
    \cos{\gamma_\pm} & -\sin{\gamma_\pm} & 0\\
    \sin{\gamma_\pm} & \cos{\gamma_\pm} & 0\\
    0 & 0 & 1
    \end{pmatrix}\begin{pmatrix}
    \sin{\beta_{13}} & 0 & -\cos{\beta_{13}} \\
    0 & 1 & 0\\
    \cos{\beta_{13}} & 0 & \sin{\beta_{13}}
    \end{pmatrix}\begin{pmatrix}
    1 & 0 & 0\\
    0 & \sin\beta_{23} & -\cos\beta_{23}\\
    0 & \cos\beta_{23} & \sin\beta_{23}
    \end{pmatrix} ~,
    \\ \label{eq:OH}
    O_H &= O_\alpha O_A
\end{align}
\end{widetext}
where $O_\alpha$ is the remaining  orthogonal $3\times 3$ matrix required to diagonalise the $CP$-even Higgs mass matrix, after the $O_A$ rotations, and
contains three small angles $\alpha_{ij}$ originating from the second term in Eq.~\eqref{CPevenMM}.

The first two rotations $R_{13}R_{23}$ transform the Higgs doublets to the ``Higgs basis'' as in Eq.~\eqref{eq:RHiggs0} where only the third scalar doublet gets a vev,
\begin{equation}
   R_{13}R_{23}
   (\Phi_1,\Phi_2,\Phi_3)^T=(\Phi_1^\prime,\Phi_2^\prime,\Phi_3^\prime)^T\,
   \label{R13R23}
\end{equation}
where
\begin{align}
    &\Phi'_{1,2}=
    \begin{pmatrix}
    \phi^{'+}_{1,2} \\ \frac{1}{\sqrt{2}} \left( \rho'_{1,2} + i \eta'_{1,2} \right)
    \end{pmatrix},\nonumber \\
    &\Phi'_{3}=
    \begin{pmatrix}
    G^{+} \\ \frac{1}{\sqrt{2}} \left( v+\rho'_{3} + i G^0 \right)
    \end{pmatrix}\, .
    \label{PhiHiggs}
\end{align}
After applying the $\beta_{13}$ and $\beta_{23}$ rotations, one obtains partially diagonalized
forms of the CP-odd and charged Higgs mass matrices, with the massless Goldstone bosons $G^0$ and $G^\pm$ already appearing in the unmixed third component of the matrices as the eigenstates. 
The final upper block $2\times 2$ rotations of the CP-odd and charged Higgs states contained in $\Phi'_{1,2}$
by the angles $\gamma$ and $\gamma_\pm$ fully diagonalize the mass matrices and define the massive eigenstates $A_1$, $A_2$ and $H_1^\pm$, $H_2^\pm$. The upper $2\times 2$ block diagonal nature of the matrices labelled by $\gamma, \gamma_{\pm}$ follows from Goldstone's theorem.
The $(13)$ and $(23)$ rotations in $O_{\alpha}$ parameterise the non-SM nature of the lightest CP-even Higgs boson $h$: if $O_{\alpha}$ were also upper block diagonal, then $h$ would have identical couplings to the SM Higgs boson.

As already anticipated in the introduction, the stringent limits from meson mixing generically suggest that the BSM Higgs bosons may be considerably heavier than the electroweak scale. It is thus motivated to consider the decoupling limit in which $v_1^2, v_2^2, v_3^2 \ll M_{1}^2, M_{2}^2$.
By examining the mass matrices one can confirm that, as anticipated above, in this limit, one finds to first approximation the result in Eq.~\eqref{approx_deg}.

Note that the difference compared to the scalar sector of Ref.~\cite{Altmannshofer:2025pjj} is the absence of the $m_{13}$ term (due to the nearest neighbour structure) and the presence of the $\lambda_{1232}$ (since we have a single spontaneously broken $U(1)_X$  symmetry instead of three softly broken $U(1)_X$ factors).

\subsection{Gauge--Higgs and Higgs self couplings}

The kinetic terms $\sum_i|D_\mu\Phi_i|^2$ give the usual gauge boson masses with $\rho=1$ preserved automatically (all $\Phi_i$ are doublets of the same hypercharge),
\begin{equation}
m_W^2=\frac{g^2v^2}{4},\qquad m_Z^2=\frac{(g^2+g'^2)v^2}{4}.
\end{equation}

The $CP$-even components of the Higgs doublets, $\rho_j$, couple to EW gauge bosons via the Feynman rules
\begin{eqnarray}
    % W-W-h vertex
W^\mu W^\nu H_j:\;i g_2 M_W g^{\mu\nu} x_j\,,\\
Z^\mu Z^\nu H_j: \frac{i g_2}{\cos\theta_W} M_Z g^{\mu\nu} x_j\,,
\end{eqnarray}
with \begin{equation}
x_j=   \sum_{k}O^H_{jk} v_k/v\,.
\end{equation}
This means that they couple like the SM Higgs times $x_j$. Since $O_H=O_\alpha O_A$ and the third row of $O_A$ is $(v_1,v_2,v_3)/v$, one has exactly $x_j=(O_\alpha)_{j3}$, so that $\sum_j x_j^2=1$ and the alignment limit, in which $h$ has SM-like gauge couplings, is reached for $(O_\alpha)_{33}\to 1$, i.e.\ $\alpha_{13},\alpha_{23}\to 0$, independently of $\tan\beta_{13}$ and $\tan\beta_{23}$.

The quartic $h_kh_lVV$ couplings are \emph{not} suppressed,
\begin{equation}
g_{h_kh_lWW}=\delta_{kl}\left(\frac{g^2}{4}\right),\qquad
g_{h_kh_lZZ}=\delta_{kl}\left(\frac{g^2+g'^2}{8}\right),
\end{equation}
since $\sum_iO^H_{ki}O^H_{li}=\delta_{kl}$, only the trilinear coupling probes alignment.

Trilinear and quartic scalar self-couplings follow from the third/fourth field derivatives of $V$ evaluated at the vacuum, rotated into the mass basis; e.g.\ for the CP-even sector,
\begin{equation}
g_{h_kh_lh_m} = -\sum_{i,j,n}O^H_{ki}O^H_{lj}O^H_{mn}\,\frac{\partial^3V}{\partial\rho_i\partial\rho_j\partial\rho_n}\bigg|_{\rm vac}\, ,
\end{equation}
and analogously with one or two factors of $i$ and the rotation for the $CP$-odd sector for $h_kA_lA_m$-type vertices, or the charged-sector rotation for $h_kH_a^+H_b^-$. As a representative example, the SM-like trilinear self-coupling from the $\lambda_3(\Phi_3^\dagger\Phi_3)^2/2$ term alone (leading order in $\varepsilon$, $O^H_{33}\to1$) reproduces the expected
\begin{equation}
g_{hhh}\simeq -3\lambda_3v_3\simeq -3\,\frac{m_h^2}{v_3}\, ,
\end{equation}
i.e.\ the usual single-doublet relation, with $\mathcal{O}(\varepsilon)$ corrections from the other nine quartics ($\lambda_1,\lambda_2,\lambda_{12},\lambda_{13},\lambda_{23},\lambda'_{12},\lambda'_{13},\lambda'_{23},\lambda_{1232}$) entering through the mixing elements $O^H_{3i}$, $i\neq3$. The full set of trilinear/quartic self-couplings among $h,H,H',A_1,A_2,H_1^\pm,H_2^\pm$ is obtained the same way; we do not tabulate all of them here as they number in the dozens, but each is a fixed linear combination of $\{\lambda_1,\lambda_2,\lambda_3,\lambda_{12},\lambda_{13},\lambda_{23},\lambda'_{12},\lambda'_{13},\lambda'_{23},\lambda_{1232}\}$ weighted by products of $O^H$, $O^A$ and $O^\pm$ matrix elements, following the same differentiation procedure used above for the mass matrices.

\subsection{Yukawa couplings in the mass basis}

%We can now calculate the Yukawa couplings of the Higgses in the physical basis with diagonal scalar and fermion mass matrices. %The quark mass eigenstates are given by diagonalising the mass matrices as in Eq.~\eqref{QMMdiag}.
Consider for this the couplings $\overline{Q}_i\,Y^{d}_{ij}\,\Phi_i\,d_R^j$ and $\overline{Q}_i\,Y^{u}_{ij}\,\tilde\Phi_i\,u_R^j$, which can be brought to an upper triangular form according to Eq.~\eqref{eq:MPhiq0}. The resulting quark mass matrices are obtained by inserting the VEVs of $\Phi_i$ according to Eq.~\eqref{PhiDecomposition}, 
while the other components yield the couplings to Higgs field states. It is immediately clear that FCNCs will arise since the Yukawa couplings to the Higgs field are not proportional to the quark mass matrices. Thus, we expect unsuppressed tree-level FCNCs in this model.

In order to discuss FCNCs in detail, we shall calculate the couplings of the quark mass eigenstates to the Higgs mass eigenstates. The latter are obtained 
by decomposing $\Phi_i$ according to Eq.~\eqref{PhiDecomposition} and then applying the rotations $O^{H,A, \pm}$ in Eq.~\eqref{Scalarotations}. Going in addition to the basis with diagonal quark mass matrices (see Eq.~\eqref{QMMdiag}) this leads to 
\begin{widetext}
\begin{align}
\label{QuarkYukawa}
-{\cal L}_Y \supset  &\left[ {\left( {\bar u_L^\alpha {\delta _{\alpha k}}
\left( {O_{\beta i}^H{H_{\beta}} - iO_{\beta i}^A {A_{\beta}}} \right) - \sqrt 2 \bar d_L^\alpha V_{k\alpha }^{{\rm{CKM}}*}O_{\beta i}^ \pm H_{\beta}^ - } \right)
U_{ik}^{u{L^*}}\frac{{M_{ij}^u}}{{{v_i }}}U_{j\gamma }^{uR}u_R^\gamma } \right.\\
&\left. { + \left( {\bar d_L^\alpha {\delta _{\alpha k}}\left( {O_{\beta i }^H{H_{\beta}} + iO_{\beta i}^A {A_{\beta}}} \right) 
+ \sqrt 2 \bar u_L^\alpha V_{\alpha k}^{{\rm{CKM}}}O_{\beta i}^ \pm H_{\beta}^ + } \right)
U_{ik}^{d{L^*}}\frac{{M_{ij}^d}}{{{v_i }}}U_{j\gamma }^{dR}d_R^\gamma }
 \right] + {\rm{h}}.{\rm{c}}.{\mkern 1mu} ,\nonumber
\end{align}
\end{widetext}
where all indices run from 1 to 3 {if we do include the Goldstones, which, however, do not give rise to flavour violation beyond the SM.}: The above expression is (fairly) compact, but rather unwieldy. It is therefore instructive to write out the quark-Higgs couplings explicitly for each sector and for each Higgs boson. Starting from
\begin{equation}
\mathcal{L}_Y^{d } =
 -
 \!\!\left( \!\!{\begin{array}{*{1}{c}}
{{\overline{Q}_1}}\\
\begin{array}{l}
{\overline{Q}_2}\\
{\overline{Q}_3}
\end{array}
\end{array}}  \!\!\right)^T\!\!\!
\begin{pmatrix}
\Phi_1\,Y^{d}_{11} & \Phi_1\,Y^{d}_{12} & \Phi_1\,Y^{d}_{13} \\
0 & \Phi_2\,Y^{d}_{22} & \Phi_2\,Y^{d}_{23} \\
0 & 0 & \Phi_3\,Y^{d}_{33}
\end{pmatrix}
\!\!\left( \!\!{\begin{array}{*{25}{c}}
{{d_R^1}}\\
\begin{array}{l}
{d_R^2}\\
{d_R^3}
\end{array}
\end{array}}  \!\!\!\right).
\label{eq:MPhiq00}
\end{equation}
we obtain the physical down-type quark mass eigenstate $d^{\alpha}=(d,s,b)$ couplings to physical neutral Higgs bosons arising from Eqs.~\eqref{PhiDecomposition}~\eqref{Scalarotations},
after diagonalising the quark mass matrices as in Eq.~\eqref{QMMdiag},
\begin{align}
     -{\cal L}^d_Y &= \frac{H_1}{\sqrt{2}} \bar d_L^\alpha \Gamma _{\alpha \beta }^{d,H_1}d_R^\beta 
   +i \frac{A_1}{\sqrt{2}} \bar d_L^\alpha \Gamma _{\alpha \beta }^{d,A_1}d_R^\beta \nonumber \\
   &+ \frac{H_2}{\sqrt{2}} \bar d_L^\alpha \Gamma _{\alpha \beta }^{d,H_2}d_R^\beta 
   +i \frac{A_2}{\sqrt{2}} \bar d_L^\alpha \Gamma _{\alpha \beta }^{d,A_2}d_R^\beta \nonumber \\
   &+\bar d_L^\alpha (M^d_{\rm diag})_{\alpha\beta}d_R^\beta+\frac{h}{\sqrt{2}} \bar d_L^\alpha \Gamma _{\alpha \beta }^{d,H_3}d_R^\beta +{\rm H.c.}
   \label{downtypecouplings}
\end{align}
Similarly, the up-type quark $u^{\alpha}=(u,c,t)$ mass eigenstate couplings to physical neutral Higgs bosons are,
  \begin{align}
     -{\cal L}^u_Y &= \frac{H_1}{\sqrt{2}} \bar u_L^\alpha \Gamma _{\alpha \beta }^{u,H_1}u_R^\beta 
   -i \frac{A_1}{\sqrt{2}} \bar u_L^\alpha \Gamma _{\alpha \beta }^{u,A_1}u_R^\beta \nonumber \\
   &+ \frac{H_2}{\sqrt{2}} \bar u_L^\alpha \Gamma _{\alpha \beta }^{u,H_2}u_R^\beta 
   -i \frac{A_2}{\sqrt{2}} \bar u_L^\alpha \Gamma _{\alpha \beta }^{u,A_2}u_R^\beta \nonumber \\
   &+\bar u_L^\alpha (M^u_{\rm diag})_{\alpha\beta}u_R^\beta+\frac{h}{\sqrt{2}} \bar u_L^\alpha \Gamma _{\alpha \beta }^{u,H_3}u_R^\beta +{\rm H.c.}\,.
   \label{uptypecouplings}
\end{align}
The quark mass eigenstate couplings to physical charged Higgs bosons are similarly obtained,
  \begin{align}
     -{\cal L}^{H^{\pm}}_Y &= {H^+_1} \bar u_L^\alpha \Gamma _{\alpha \beta }^{ud,{H^+_1}}d_R^\beta 
  +{H^+_2} \bar u_L^\alpha \Gamma _{\alpha \beta }^{ud,{H^+_2}}d_R^\beta 
  \nonumber \\
   &- {H^-_1} \bar d_L^\alpha \Gamma _{\alpha \beta }^{du,{H^-_1}}u_R^\beta 
  -{H^-_2} \bar d_L^\alpha \Gamma _{\alpha \beta }^{du,{H^-_2}}u_R^\beta \nonumber \\
   &+H.c.
   \label{chargedcouplings}
\end{align}
It is clear that physical flavour-changing processes depend on the various $\Gamma$ matrices which appear in the above expressions and are defined as follows, for the neutral Higgs couplings with $q=u,d$,
\begin{align}
    \Gamma^{q,H_1}
    &=U^{q\dagger}_LY^{q,H_1}U^{q}_R, \ \  
    \Gamma^{q,A_1}
    =U^{q\dagger}_LY^{q,A_1}U^{q}_R, \nonumber \\
    \Gamma^{q,H_2}
    &=U^{q\dagger}_LY^{q,H_2}U^{q}_R, \ \  
    \Gamma^{q,A_2}
    =U^{q\dagger}_LY^{q,A_2}U^{q}_R, \nonumber \\
    \Gamma^{q,H_3}
    &=U^{q\dagger}_LY^{q,H_3}U^{q}_R,
    \label{Gamma}
\end{align}
and for the charged Higgs couplings,
\begin{align}
    \Gamma^{ud,H_1^+}
    &=U^{u\dagger}_LY^{d,H_1^+}U^{d}_R, \nonumber \\ 
 \Gamma^{ud,H_2^+}
    &=U^{u\dagger}_LY^{d,H_2^+}U^{d}_R, \nonumber \\
     \Gamma^{du,H_1^-}
    &=U^{d\dagger}_LY^{u,H_1^-}U^{u}_R, \nonumber \\ 
 \Gamma^{du,H_2^-}
    &=U^{d\dagger}_LY^{u,H_2^-}U^{u}_R.
\end{align}
The matrix $Y$ which is sandwiched between the unitary quark rotations (similar to quark mass matrices) %in the above expressions involves the triangular quark Yukawa matrices
but multiplied row by row by the Higgs fields. After including the effect of Higgs mixing,
\begin{align}
    Y^{q,H_1}&= 
\begin{pmatrix}
O^H_{11}\,Y^{q}_{11} & O^H_{11}\,Y^{q}_{12} & O^H_{11} \,Y^{q}_{13} \\
0 & O^H_{12}\,Y^{q}_{22} & O^H_{12}\,Y^{q}_{23} \\
0 & 0 & O^H_{13}\,Y^{q}_{33}
\end{pmatrix}, \nonumber \\
  Y^{q,H_2}&= 
\begin{pmatrix}
O^H_{21}\,Y^{q}_{11} & O^H_{21}\,Y^{q}_{12} & O^H_{21} \,Y^{q}_{13} \\
0 & O^H_{22}\,Y^{q}_{22} & O^H_{22}\,Y^{q}_{23} \\
0 & 0 & O^H_{23}\,Y^{q}_{33}
\end{pmatrix}, \nonumber \\
  Y^{q,H_3}&= 
\begin{pmatrix}
O^H_{31}\,Y^{q}_{11} & O^H_{31}\,Y^{q}_{12} & O^H_{31} \,Y^{q}_{13} \\
0 & O^H_{32}\,Y^{q}_{22} & O^H_{32}\,Y^{q}_{23} \\
0 & 0 & O^H_{33}\,Y^{q}_{33}
\end{pmatrix},
\label{YHmix}
\end{align}
with analogous expressions for $CP$-odd and charged Higgs, replacing $O^H$ by $O^A$ and $O^\pm$. 
\section{Approximations and analytic estimates}
\label{approx}

As one can see from the scalar mass matrices in Eq.~\eqref{CPevenMM},
\begin{align}
    O_A\approx O_{\pm}\approx O_H \approx O\,,
    \label{Oapprox}
\end{align}
for heavy new Higgses, as the corresponding mass matrices only differ by orders of $v^2/M^2$. $O$ is the matrix that diagonalises the bilinear mass-squared matrix, as given in Eq.~\eqref{3R} (or Eq.~\eqref{smallangle} in the small-angle approximation).
In the approximation in Eq.~\eqref{Oapprox}, the lightest Higgs boson $h$ will have identical couplings to the Higgs boson of the SM since the matrix $O_{\alpha}$ defined in Eq.~\eqref{eq:OH} will be the unit matrix. Furthermore, we can write
\begin{align}
   Y^{q,H_i}= Y^{q,A_i}= Y^{q,H_i^{\pm}} \equiv  Y^{q,i}
\end{align}
and drop the superscripts $H,A,H^{\pm}$. Then the $CP$-even and $CP$-odd Higgs may be combined as
\begin{align}
    \frac{(H_i\pm iA_i)}{\sqrt{2}}
    \label{comb}
\end{align}
where the plus sign is for the down-type quark couplings and the minus sign is for the up-type couplings, arising from the complex conjugation in 
the definition of the Higgs doublets which couple to up-type quarks $\tilde\Phi_a = i\sigma_2 \Phi_a^\ast$.\footnote{The combination in Eq.~\eqref{comb} will lead to cancellations in $\Delta F=2$ processes, as we will see later.}

{Assuming small-angle mixing in the left-handed unitary quark mixing matrices $U^q_L$, taking into account that the right-handed rotations are further suppressed by small quark mass ratios} and small-angle Higgs mixing in the (assumed common) orthogonal matrices $O$, as in Eq.~\eqref{smallangle}, we can make some analytical approximations to flavour-changing couplings and processes, and hence gain some insight into the numerical results. The down-type quark mass eigenstate $d^{\alpha}=(d,s,b)$ couplings to physical neutral Higgs bosons in Eq.~\eqref{downtypecouplings} then simplify to
\begin{align}
     -{\cal L}^d_Y &= 
     \frac{(H_1+ iA_1)}{\sqrt{2}}
     \bar d_L^\alpha 
     \Gamma _{\alpha \beta }^{d,1}d_R^\beta \nonumber \\
   &+ \frac{(H_2 + iA_2)}{\sqrt{2}}\bar d_L^\alpha \Gamma _{\alpha \beta }^{d,2}d_R^\beta \nonumber \\
   &+\frac{(v+h)}{\sqrt{2}} \bar d_L^\alpha \Gamma _{\alpha \beta }^{d,3}d_R^\beta +h.c.\,,
   \label{approxdowntypecouplings}
\end{align}
where 
 \begin{align}
    \Gamma^{d,1}&\approx  
    U^{d\dagger}_L
\begin{pmatrix}
Y^{d}_{11} & Y^{d}_{12} & Y^{d}_{13} \\
0 & -\theta_{12}\,Y^{d}_{22} & -\theta_{12}\,Y^{d}_{23} \\
0 & 0 & 0
\end{pmatrix}, \nonumber \\
\Gamma^{d,2}&\approx  
    U^{d\dagger}_L
\begin{pmatrix}
\theta_{12}\,Y^{d}_{11} & \theta_{12}\,Y^{d}_{12} & \theta_{12}\,Y^{d}_{13} \\
0 & Y^{d}_{22} & Y^{d}_{23} \\
0 & 0 & -\theta_{23}\, Y^{d}_{33}
\end{pmatrix}, \nonumber \\
\Gamma^{d,3}&\approx  
    U^{d\dagger}_L 
    \begin{pmatrix}
\theta_{13}\,Y^{d}_{11} & \theta_{13}\,Y^{d}_{12} & \theta_{13}\,Y^{d}_{13} \\
0 & \theta_{23}\,Y^{d}_{22} & \theta_{23}\, Y^{d}_{23} \\
0 & 0 &  Y^{d}_{33}
\end{pmatrix}\,,
\label{YH}
\end{align}
and from Eqs.~\eqref{eq:vevphi} and~\eqref{theta12},
\begin{align}
\theta_{12} \approx \frac{v_1}{v_2},\ \
\theta_{13} \approx \frac{v_1}{v_3},\ \
\theta_{23} \approx \frac{v_2}{v_3}.
\label{theta_i}
\end{align}
Now, since we are in the mass eigenbasis, $d^{\alpha}=(d,s,b)$, the mass matrix is diagonal with its elements being equal to the physical quark masses,
\begin{align}
  M^d_{\rm diag}=\frac{v}{\sqrt{2}}\Gamma^{d,3}\approx 
    \begin{pmatrix}
m_d & 0 & 0 \\
0 & m_s & 0 \\
0 & 0 & m_b
\end{pmatrix},
\label{Md}
\end{align}
where the quark masses are given by Eq.~\eqref{quarkmasses}.

\begin{equation}
    \begin{aligned}
m_d \simeq \frac{v_1}{\sqrt{2}}\,{Y_{11}^{d}},\;
m_s \simeq \frac{v_2}{\sqrt{2}}\,{Y_{22}^{d}},\;
m_b \simeq \frac{v_3}{\sqrt{2}}\,{Y_{33}^{d}}.   \end{aligned}
\label{quarkmasses_down}
\end{equation}
The light SM-like Higgs $h$ couplings to quarks are also diagonal since it appears in the combination $\frac{(v+h)}{\sqrt{2}}$, so we have the important result that there are no FCNCs from $h$ exchange.

The unitary matrix $U^{d}_L$ is determined by Eq.~\eqref{QMMdiag}. In a small-angle approximation, 
\begin{equation}
    U^{d \dagger}_L \approx 
    \begin{pmatrix}
1  & -\theta_{12}^d &   -\theta_{13}^d+\theta_{12}^d\theta_{23}^d \\
 \theta_{12}^d & 1 &  -\theta_{23}^d \\
 \theta_{13}^d &  \theta_{23}^d &  1
\end{pmatrix},
\label{smallangleUdL}
\end{equation}
we find
\begin{align}
  \theta_{12}^d  \approx  \theta_{12} \frac{Y^{d}_{12}}{Y^{d}_{22}}, \ \ 
  \theta_{13}^d  \approx  \theta_{13} \frac{Y^{d}_{13}}{Y^{d}_{33}}, \ \ 
  \theta_{23}^d  \approx  \theta_{23} \frac{Y^{d}_{23}}{Y^{d}_{33}}.
  \label{relations}
\end{align}
The term $\theta_{12}^d\theta_{23}^d$ in the $(1,3)$ entry of Eq.~\eqref{smallangleUdL} is required by unitarity; it only affects $b\to d$ couplings and does not enter the $s\to d$ and $b\to s$ transitions considered below.

\subsection{$K^0-\bar K^0$ Mixing}

Neutral kaon mixing ($K^0-\bar K^0$ where $K^0=d\bar s$ and $\bar K^0=s\bar d$) may be mediated by tree-level neutral heavy Higgs exchange. The relevant couplings arise from the first two lines of Eq.~\eqref{approxdowntypecouplings}, from which we obtain, using  Eqs.~\eqref{YH} and~\eqref{smallangleUdL},
\begin{align}
&    \frac{(H_1+ iA_1)}{\sqrt{2}}(\bar d_L s_R) Y^d_{12}
    +\frac{(H_1+ iA_1)}{\sqrt{2}}(\bar s_L d_R) \theta_{12}^dY^d_{11}
    \nonumber \\
     + & \frac{(H_2+ iA_2)}{\sqrt{2}}(\bar s_L d_R)
     \theta_{12}^d\theta_{12}
     Y^d_{11} +H.c.
     \label{kaoncouplings}
\end{align}
where the following coupling cancels 
\begin{align}
\frac{(H_2+ iA_2)}{\sqrt{2}}(\bar d_L s_R)
(\theta_{12} Y^d_{12}-\theta_{12}^d Y^d_{22})
      \approx 0
      \label{cancel}
\end{align}
due to the first relation in Eq.~\eqref{relations}. This cancellation is clearly independent of the amount of down-type mixing. The largest coupling in Eq.~\eqref{kaoncouplings} is the first term, 
which yields unsuppressed strangeness-changing $(\bar d_L s_R)$ couplings to the $(H_1+ iA_1)$ heavy Higgs combination. However, this term by itself yields two amplitudes for $(\bar d_L s_R)^2$, one due to $H_1$ and one due to $A_1$, which cancel each other due to the relative factor of $(i)^2$ in the amplitudes. 
The same is true for the second and third couplings in Eq.~\eqref{kaoncouplings}. This means that only mixed helicity operators like $(\bar s_R d_L)(\bar s_L d_R)$ arising from the (Hermitian conjugated) first and second coupling in Eq.~\eqref{kaoncouplings} and mediated by $H_1$ and $A_1$ (which add constructively in this case due to the Hermitian conjugation) will contribute to Kaon mixing~\footnote{Because of the cancellation in Eq.~\eqref{cancel} there are no mixed operators involving $(H_2+ iA_2)$, hence these Higgs will not contribute to Kaon mixing at all.}. Explicitly, we find the following unique $\Delta S=2$ operator relevant for $K^0-\bar K^0$ mixing:
\begin{align}
    \frac{1}{M_1^2}\theta_{12}^dY^d_{12}Y^d_{11}
    (\bar s_R d_L)(\bar s_L d_R),
\end{align}
which may be expressed as, 
\begin{align}
    \frac{1}{M_1^2}(\theta_{12}^d)^2
    \tan^2 \beta_{13}
    \left(
    \frac{2m_dm_s}{v^2}
\right)
    (\bar s_R d_L)(\bar s_L d_R),
    \label{kaonmixingop}
\end{align}
using 
Eqs.~\eqref{theta_i}, \eqref{quarkmasses_down} and~\eqref{relations},
leading to an experimental limit on $M_1$, depending linearly on both $\theta_{12}^d$ and $\tan \beta_{13}$ (defined in Eq.~\eqref{beta}), with no limit on $M_2$ from kaon mixing due to the cancellations discussed above. 

The $CP$-conserving kaon mixing mass difference $\Delta m_K$ constrains the scale of new physics to be about $\Lambda\gtrsim 2\times  10^4\ {\rm TeV}$, and since $\sqrt{\frac{2m_dm_s}{v^2}}\sim 10^{-4}$, we find very roughly,
\begin{align}
   M_1\gtrsim \theta_{12}^d
    \tan \beta_{13}
    (2\ {\rm TeV})\,.
       \label{kaonmixingbound}
\end{align}
In the next section we shall give more precise numerical limits assuming $\theta_{12}^d= \theta_C$ and $\theta_{12}^d= \theta_C/2$, where $\theta_C\approx \lambda$ is the Cabibbo angle or Wolfenstein parameter.

\subsection{$D^0-\bar D^0$ mixing}

Neutral $D^0-\bar D^0$ mixing (where $D^0=c\bar u$ and $\bar D^0=u\bar c$) may also be mediated by tree-level neutral heavy Higgs exchange. The relevant couplings are similar to those in Eq.~\eqref{kaoncouplings}, but with $d\rightarrow u$, $s\rightarrow c$, and a sign change in the $CP$-odd Higgs couplings,
\begin{align}
&    \frac{(H_1-iA_1)}{\sqrt{2}}(\bar u_L c_R) Y^u_{12}
    +\frac{(H_1- iA_1)}{\sqrt{2}}(\bar c_L u_R) \theta_{12}^uY^u_{11}
    \nonumber \\
     + & \frac{(H_2- iA_2)}{\sqrt{2}}(\bar c_L u_R)
     \theta_{12}^u\theta_{12}
     Y^u_{11} +{\rm h.c.},
     \label{D0couplings}
\end{align}
where the following coupling cancels (c.f.~Eq.~\eqref{cancel}),
\begin{align}
\frac{(H_2-iA_2)}{\sqrt{2}}(\bar u_L c_R)
(\theta_{12} Y^u_{12}-\theta_{12}^u Y^u_{22})
      \approx 0\,,
      \label{cancel2}
\end{align}
due to the relations
\begin{align}
  \theta_{12}^u  \approx  \theta_{12} \frac{Y^{u}_{12}}{Y^{u}_{22}}, \ \ 
  \theta_{13}^u  \approx  \theta_{13} \frac{Y^{u}_{13}}{Y^{u}_{33}}, \ \ 
  \theta_{23}^u  \approx  \theta_{23} \frac{Y^{u}_{23}}{Y^{u}_{33}},
  \label{relationsup}
\end{align}
which are the analogues of those in the down sector. The up-type quark masses are similarly,
\begin{equation}
    \begin{aligned}
m_u \simeq \frac{v_1}{\sqrt{2}}\,{Y_{11}^{u}},\;
m_c \simeq \frac{v_2}{\sqrt{2}}\,{Y_{22}^{u}},\;
m_t \simeq \frac{v_3}{\sqrt{2}}\,{Y_{33}^{u}}.   \end{aligned}
\label{quarkmasses_up}
\end{equation}
Analogous results follow as for kaon mixing, including the cancellations between $H_i$ and $A_i$ amplitudes for the operator $(\bar u_L c_R)^2$.
This means that only mixed helicity operators like $(\bar c_R u_L)(\bar c_L u_R)$ contribute, mediated by $H_1$ and $A_1$ (which add constructively in this case due to the Hermitian conjugation) will contribute to $D^0-\bar D^0$ mixing~\footnote{Because of the cancellation in Eq.~\eqref{cancel2} there are no mixed operators involving $(H_2- iA_2)$, hence these Higgs will not contribute to $D^0-\bar D^0$ mixing at all.}. In the end, using Eqs.~\eqref{relationsup} and~\eqref{quarkmasses_up},
we find the following unique operator relevant for $D^0-\bar D^0$ mixing:
\begin{align}
    \frac{1}{M_1^2}(\theta_{12}^u)^2
    \tan^2 \beta_{13}
    \left(
    \frac{2m_um_c}{v^2}
\right)
    (\bar c_R u_L)(\bar c_L u_R),
    \label{D0mixingop}
\end{align}
analogous to the kaon mixing operator in Eq.~\eqref{kaonmixingop}. This leads to an experimental limit on $M_1$, depending linearly on both $\theta_{12}^u$ and $\tan \beta_{13}$ (defined in Eq.~\eqref{beta}). There is no limit on $M_2$ from $D^0-\bar D^0$ mixing due to the cancellations discussed above, as was also the case for kaon mixing.

$CP$-conserving $D^0-\bar D^0$ mixing constrains the scale of new physics to be about $\Lambda\gtrsim 4\times  10^3\ {\rm TeV}$, and since $\sqrt{\frac{2m_um_c}{v^2}}\sim 3\times 10^{-4}$, we find very roughly,
\begin{align}
   M_1\gtrsim \theta_{12}^u
    \tan \beta_{13}
    (1.2\ {\rm TeV})\,,
       \label{D0mixingbound}
\end{align}
which may be compared to the kaon mixing bound in Eq.~\eqref{kaonmixingbound}. In the next section we shall give more precise numerical limits assuming $\theta_{12}^u= \theta_C$ and $\theta_{12}^u= \theta_C/2$, where $\theta_C\approx \lambda$ is the Cabibbo angle or Wolfenstein parameter.

\subsection{$b\to s$ flavour-changes}

Due to the cancellations in the Kaon and $D^0-\bar D^0$ operators discussed above, there is no limit on the mass scale $M_2$ coming from these processes. The best constraints on $M_2$ come instead from operators mediated by heavy Higgs exchange which contribute to $b\to s$ transitions. In particular, tree-level heavy neutral Higgs exchange mediating $B_s\rightarrow \mu^+\mu^-$ and a box diagram involving $W$ and heavy charged Higgs exchange for $B_s-\bar B_s$ mixing. Here we shall focus on the former process which is relevant for the flavour violation in the down sector, leaving the latter process (sensitve to flavour violation in the up sector) to the next section.

The relevant couplings arise from the first two lines of Eq.~\eqref{approxdowntypecouplings}, from which we obtain, using  Eqs.~\eqref{YH} and~\eqref{smallangleUdL},
\begin{align}
&    \frac{(H_1+ iA_1)}{\sqrt{2}}(\bar s_L b_R)
(\theta^d_{12} Y^d_{13}-\theta_{12} Y^d_{23})
 \nonumber \\
   + &\frac{(H_1+ iA_1)}{\sqrt{2}}(\bar b_L s_R) 
(\theta^d_{13} Y^d_{12}-\theta^d_{23} \theta_{12} Y^d_{22})
   \nonumber \\
     + & \frac{(H_2+ iA_2)}{\sqrt{2}}(\bar s_L b_R)
    (Y^d_{23} + \theta^d_{12} \theta_{12} Y^d_{13}+ \theta^d_{23} \theta_{23} Y^d_{33})
      \nonumber \\
     + &     \frac{(H_2+ iA_2)}{\sqrt{2}}(\bar b_L s_R)
(\theta_{23}^d Y^d_{22}+ \theta_{13}^d \theta_{12} Y^d_{12})
          +{\rm h.c.}\,.
     \label{Bscouplings}
\end{align}
The $(H_1+ iA_1)$ exchange operators lead to limits on $M_1$ which cannot compete with those arising from kaon mixing, so we focus only on $(H_2+ iA_2)$ exchange operators leading to limits on $M_2$, which is unconstrained by kaon mixing. 

The muon couples in an unsuppressed way to $(H_2+ iA_2)$ with a Yukawa coupling $Y^e_{22}= \sqrt{2}m_{\mu}/v_2$. The largest $b-s$ flavour changing coupling of quarks to $(H_2+ iA_2)$ comes from the third line of Eq.~\eqref{Bscouplings}, with the unsuppressed Yukawa coupling $Y^d_{23}$ term dominating. Then the leading operator which contributes to 
$B_s\rightarrow \mu^+\mu^-$  is 
\begin{align}
    \frac{1}{M_2^2}Y^d_{23}Y^e_{22}
    (\bar s_L b_R)(\bar \mu_R \mu_L),
\end{align}
which may be expressed as, 
\begin{align}
    \frac{1}{M_2^2}(\theta_{23}^d)
    \tan^2 \beta_{23}
    \left(
    \frac{2m_bm_{\mu}}{v^2}
\right)
   (\bar s_L b_R)(\bar \mu_R \mu_L),
    \label{Bsmumuop}
\end{align}
using Eqs.~\eqref{theta_i}, \eqref{quarkmasses_down} and~\eqref{relations}.
There is also a subdominant operator which can be neglected: 
\begin{align}
    \frac{1}{M_2^2}(\theta_{23}^d)
    \tan^2 \beta_{23}
    \left(
    \frac{2m_sm_{\mu}}{v^2}
\right)
   (\bar s_R b_L)(\bar \mu_L \mu_R),
    \label{Bsmumuop2}
\end{align}
since it is smaller by a factor of $m_s/m_b$.
Note that the operators $ (\bar s_L b_R)(\bar \mu_L \mu_R)$ and $ (\bar s_R b_L)(\bar \mu_R \mu_L)$ vanish due to the cancellation between $H_2$ and $A_2$.

The limits on the leading operator above are very subtle since they depend on mixing with SM operators, and this will be discussed in the next section. However very roughly $B_s\rightarrow \mu^+\mu^-$
constrains the scale of new physics from the above operator to be about $\Lambda\gtrsim 100\ {\rm TeV}$, and since $\sqrt{\frac{2m_bm_{\mu}}{v^2}}\sim 4\times 10^{-3}$, we find very roughly,
\begin{align}
   M_2\gtrsim \sqrt{\theta_{23}^d}
    \tan \beta_{23}
    (0.4\ {\rm TeV}).
       \label{Bsmumubound}
\end{align}
This is much weaker than the previous limits on $M_1$ 
in Eqs.~\eqref{kaonmixingbound} and~\eqref{D0mixingbound}, bearing in mind that $\tan \beta_{13}\gg \tan \beta_{23}$, and gives some hope that the Higgs bosons $H_2$ and $A_2$ could eventually be produced at a future collider.

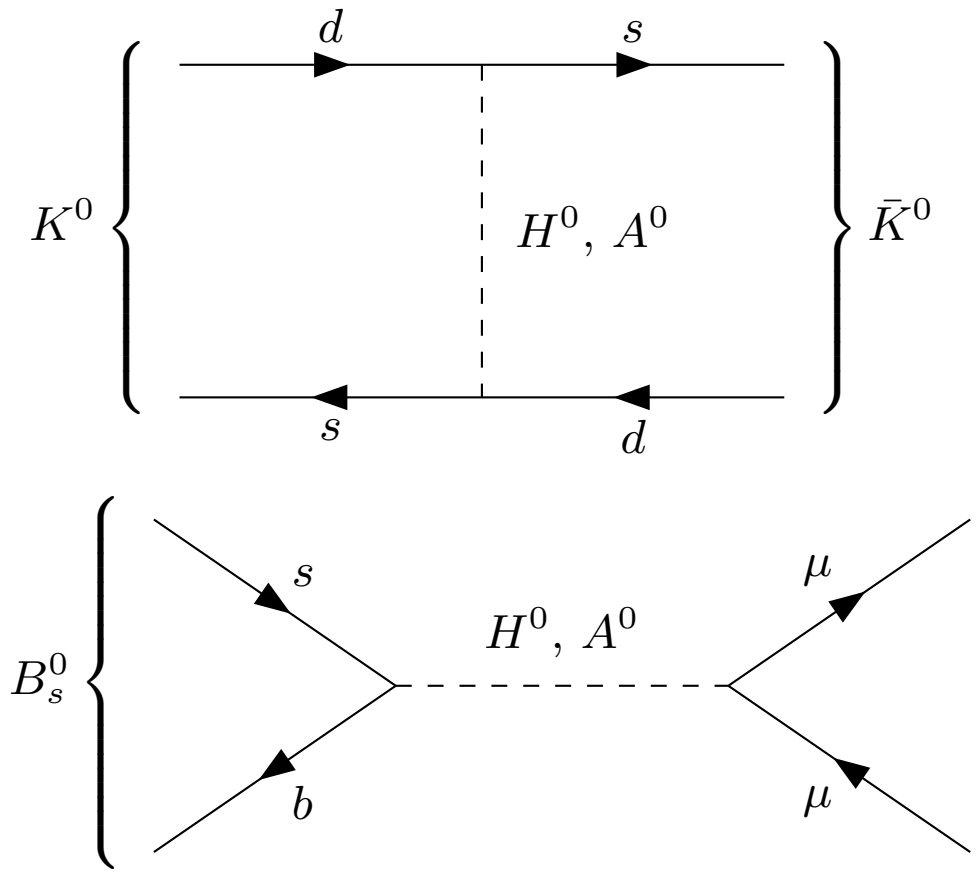
\begin{figure}
\begin{tikzpicture}[
    % arrowhead drawn as a small pic; "sloped" turns it along the line
    qarrow/.pic={\fill (0.13,0) -- (-0.11,0.085) -- (-0.11,-0.085) -- cycle;},
  ]
  % external points
  \coordinate (i1) at (0.0, 2.2);
  \coordinate (i2) at (0.0, 0.0);
  \coordinate (f1) at (4.0, 2.2);
  \coordinate (f2) at (4.0, 0.0);
  % vertices
  \coordinate (v1) at (2.0, 2.2);
  \coordinate (v2) at (2.0, 0.0);

  % quark lines: start / end / label anchor / label
  % upper line d -> s; lower line has fermion flow d -> s from right
  % to left, i.e. incoming sbar and outgoing dbar
  \foreach \qstart/\qend/\qanchor/\qname in {
      i1/v1/south/d, v1/f1/south/s,
      f2/v2/north/d, v2/i2/north/s}
  {
    \draw (\qstart) -- pic[midway, sloped, allow upside down] {qarrow}
          node[midway, anchor=\qanchor, inner sep=4pt] {$\qname$} (\qend);
  }

  % neutral heavy Higgs exchange
  \draw[dashed] (v1) -- (v2);
  \node[right=3pt] at (2.0, 1.1) {$H^0,\,A^0$};

  % meson labels with braces
  \node[left]  at (-0.05, 1.1)
       {$K^0\left\{\rule[-1.2cm]{0pt}{2.4cm}\right.$};
  \node[right] at ( 4.05, 1.1)
       {$\left.\rule[-1.2cm]{0pt}{2.4cm}\right\}\bar K^0$};
\end{tikzpicture}

\begin{tikzpicture}[
    % arrowhead drawn as a small pic; "sloped" turns it along the line
    qarrow/.pic={\fill (0.13,0) -- (-0.11,0.085) -- (-0.11,-0.085) -- cycle;},
  ]
  % external points
  \coordinate (i1) at (0.0, 2.2);
  \coordinate (i2) at (0.0, 0.0);
  \coordinate (f1) at (5.4, 2.2);
  \coordinate (f2) at (5.4, 0.0);
  % vertices
  \coordinate (v)  at (1.6, 1.1);
  \coordinate (w)  at (3.8, 1.1);

  % fermion lines: start / end / label anchor / label
  % quarks: fermion flow s -> b, i.e. incoming s and incoming bbar
  % muons:  fermion flow from lower right to upper right,
  %         i.e. outgoing mu+ (lower) and outgoing mu- (upper)
  \foreach \qstart/\qend/\qanchor/\qname in {
      i1/v/south west/s,  v/i2/north west/b,
      f2/w/north east/\mu, w/f1/south east/\mu}
  {
    \draw (\qstart) -- pic[midway, sloped, allow upside down] {qarrow}
          node[midway, anchor=\qanchor, inner sep=3pt] {$\qname$} (\qend);
  }

  % neutral heavy Higgs in the s-channel
  \draw[dashed] (v) -- node[above=2pt] {$H^0,\,A^0$} (w);

  % meson label with brace
  \node[left] at (-0.05, 1.1)
       {$B_s^0\left\{\rule[-1.2cm]{0pt}{2.4cm}\right.$};
\end{tikzpicture}
\caption{Feynman diagrams showing the tree-level contributions to Kaon mixing and $B_s\to\mu^+\mu^-$. Note that in the $CP$-conserving limit, the contributions of $A^0$ and $H^0$ cancel in the Wilson coefficient $C_2$ governing Kaon mixing, while they add up in $C_4$. For $B_s\to\mu^+\mu^-$, the $CP$-even ($CP$-odd) Higgs generates $C_S$ ($C_P$), and only the latter interferes with the SM.}
\end{figure}

\subsection{Lepton Flavour Violation (LFV)}

The same procedure that was followed in the previous two subsections may be repeated for leptons, but with some important differences, due to the altered family charge assignments. In particular, the charged lepton coupling matrix in 
Eq.~\eqref{eq:MPhi_e} is now a lower triangular matrix,
\begin{equation}
-\mathcal{L}_{e} =
 \!\!\left( \!\!{\begin{array}{*{1}{c}}
{{\overline{L}_1}}\\
\begin{array}{l}
{\overline{L}_2}\\
{\overline{L}_3}
\end{array}
\end{array}}  \!\!\right)^T
\begin{pmatrix}
\Phi_1\,Y^{e}_{11} & 0 & 0 \\
\Phi_1\,Y^{e}_{21} & \Phi_2\,Y^{e}_{22} & 0 \\
\Phi_1\,Y^{e}_{31} & \Phi_2\,Y^{e}_{32} & \Phi_3\,Y^{e}_{33}
\end{pmatrix}
\!\!\left( \!\!{\begin{array}{*{25}{c}}
{{e_R^1}}\\
\begin{array}{l}
{e_R^2}\\
{e_R^3}
\end{array}
\end{array}}  \!\!\right)
\label{eq:MPhi_e2}
\end{equation}
which has a transposed structure as compared to the down-type operators in Eq.~\eqref{eq:MPhiq0}. From this starting point, the flavour-changing lepton couplings may be derived exactly as for the quark sector. It is sufficient here to detail only the approximate forms for the flavour-changing couplings using the approximations of the previous subsection.

In the approximations used above,
the charged lepton mass eigenstate $e^{\alpha}=(e,\mu,\tau)$ couplings to physical neutral Higgs bosons are,
\begin{align}
     -{\cal L}^e_Y &= 
     \frac{(H_1+ iA_1)}{\sqrt{2}}
     \bar e_L^\alpha 
     \Gamma _{\alpha \beta }^{e,1}e_R^\beta \nonumber \\
   &+ \frac{(H_2 + iA_2)}{\sqrt{2}}\bar e_L^\alpha \Gamma _{\alpha \beta }^{e,2}e_R^\beta \nonumber \\
   &+\frac{(v+h)}{\sqrt{2}} \bar e_L^\alpha \Gamma _{\alpha \beta }^{e,3}e_R^\beta +H.c.
   \label{approxchargedleptoncouplings}
\end{align}
where 
 \begin{align}
    \Gamma^{e,1}&\approx  
    \begin{pmatrix}
Y^{e}_{11} & 0 & 0 \\
Y^{e}_{21} & -\theta_{12}\,Y^{e}_{22} & 0 \\
Y^{e}_{31} & -\theta_{12}\,Y^{e}_{32} & 0
\end{pmatrix}
     U^e_R, \nonumber \\
\Gamma^{e,2}&\approx  
\begin{pmatrix}
\theta_{12}\,Y^{e}_{11} & 0 & 0 \\
\theta_{12}\,Y^{e}_{21} & Y^{e}_{22} & 0 \\
\theta_{12}\,Y^{e}_{31} & Y^{e}_{32} & -\theta_{23}\,Y^{e}_{33}
\end{pmatrix} U^e_R, \nonumber \\
\Gamma^{e,3}&\approx  
    \begin{pmatrix}
\theta_{13}\,Y^{e}_{11} & 0 & 0 \\
\theta_{13}\,Y^{e}_{21} & \theta_{23}\,Y^{e}_{22} & 0 \\
\theta_{13}\,Y^{e}_{31} & \theta_{23}\,Y^{e}_{32} & Y^{e}_{33}
\end{pmatrix} U^e_R.
\label{YeH}
\end{align}
In a small-angle approximation, 
\begin{equation}
    U^{e}_R \approx
    \begin{pmatrix}
1  & \theta_{12}^e &   \theta_{13}^e \\
 -\theta_{12}^e & 1 &  \theta_{23}^e \\
 \theta_{12}^e\theta_{23}^e-\theta_{13}^e &  -\theta_{23}^e &  1
\end{pmatrix},
\label{smallangleUdR}
\end{equation}
we find the right-handed charged lepton angles,
\begin{align}
  \theta_{12}^e  \approx  \theta_{12} \frac{Y^{e}_{21}}{Y^{e}_{22}}, \ \ 
  \theta_{13}^e  \approx  \theta_{13} \frac{Y^{e}_{31}}{Y^{e}_{33}}, \ \ 
  \theta_{23}^e  \approx  \theta_{23} \frac{Y^{e}_{32}}{Y^{e}_{33}},
  \label{erelations}
\end{align}
and the charged lepton masses,
\begin{equation}
    \begin{aligned}
m_e \simeq \frac{v_1}{\sqrt{2}}\,{Y_{11}^{e}},\;
m_{\mu} \simeq \frac{v_2}{\sqrt{2}}\,{Y_{22}^{e}},\;
m_{\tau} \simeq \frac{v_3}{\sqrt{2}}\,{Y_{33}^{e}}.   \end{aligned}
\label{chargedleptonmasses}
\end{equation}
The usual lepton flavour violating (LFV) processes may be considered. However, it turns out that none of them gives stronger limits on $M_1$ and $M_2$ than those arising from flavour-changing processes in the quark sector. It suffices to consider two examples 
of LFV processes to illustrate this, namely $\mu^- \rightarrow e^-e^+e^-$ and $\tau^- \rightarrow \mu^-\mu^+\mu^-$ which are each mediated by tree-level heavy Higgs exchange.

\subsubsection{ $\mu^- \rightarrow e^-e^+e^-$ ($\mu3e$)}

The relevant couplings for $\mu3e$ arise from first two lines of Eq.~\eqref{approxchargedleptoncouplings}, from which we obtain,
using  Eqs.~\eqref{YeH} and~\eqref{smallangleUdR},
\begin{align}
&    \frac{(H_1+ iA_1)}{\sqrt{2}}(\bar e_L e_R)Y^e_{11} 
\nonumber \\
+ &\frac{(H_1+ iA_1)}{\sqrt{2}}(\bar e_L \mu_R) \theta^e_{12} Y^e_{11}
 \nonumber \\
   + &\frac{(H_1+ iA_1)}{\sqrt{2}}(\bar \mu_L e_R) Y^e_{21}
   \nonumber \\
+ &    \frac{(H_2+ iA_2)}{\sqrt{2}}(\bar e_L e_R)\theta_{12}Y^e_{11} 
\nonumber \\
+ &\frac{(H_2+ iA_2)}{\sqrt{2}}(\bar e_L \mu_R) \theta_{12}\theta^e_{12} Y^e_{11}
 +H.c.
\label{emucouplings}
\end{align}
where the following coupling cancels 
\begin{align}
\frac{(H_2+ iA_2)}{\sqrt{2}}(\bar \mu_L e_R)
(\theta_{12} Y^e_{21}-\theta_{12}^e Y^e_{22})
      \approx 0
      \label{ecancel}
\end{align}
due to the first relation in Eq.~\eqref{erelations} (c.f. Eqs.~\eqref{cancel} and~\eqref{cancel2}).
This cancellation is independent of the amount of charged lepton mixing. 
This implies that the operator $(\bar e_R \mu_L)(\bar e_L e_R)$ 
mediated by $(H_2+ iA_2)$ is zero since the
coupling to $(\bar e_R \mu_L)$ (the H.c. combination of Eq.~\eqref{ecancel} ) is absent.
The operators $(\bar e_L \mu_R)(\bar e_L e_R)$ and $(\bar e_R \mu_L)(\bar e_R e_L)$ are also zero since the CP-even $H_i$ and CP-odd $A_i$ exchange amplitudes cancel against each other, as discussed earlier for kaon mixing. 
The non-zero operators for $\mu3e$ are then as follows:
\begin{align}
    & \frac{1}{M_1^2}Y^e_{21}Y^e_{11} 
    (\bar e_R \mu_L)(\bar e_L e_R), \\
    & 
     \frac{1}{M_1^2}\theta^e_{12}(Y^e_{11})^2
    (\bar e_L \mu_R)(\bar e_R e_L), \\
     & 
     \frac{1}{M_2^2}\theta^e_{12}\theta^2_{12}(Y^e_{11})^2
    (\bar e_L \mu_R)(\bar e_R e_L).
\end{align}
Using Eqs.~\eqref{erelations} and~\eqref{chargedleptonmasses} these operators may be expressed as,
\begin{align}
    & \frac{1}{M_1^2}
 (\theta_{12}^e)
    \tan^2 \beta_{13}
    \left(
    \frac{2m_em_{\mu}}{v^2}
\right)
        (\bar e_R \mu_L)(\bar e_L e_R) ,\label{M1dom}\\
    & 
     \frac{1}{M_1^2}
      (\theta_{12}^e)
    \tan^2 \beta_{13}
    \left(
    \frac{2m^2_e}{v^2}
\right)
    (\bar e_L \mu_R)(\bar e_R e_L) ,\label{M1subdom} \\
     & 
     \frac{1}{M_2^2}
 (\theta_{12}^e)
    \tan^2 \beta_{23}
    \left(
    \frac{2m^2_e}{v^2}
\right)
         (\bar e_L \mu_R)(\bar e_R e_L).
         \label{M2dom}
\end{align}
where the dominant first operator above may be compared to the kaon mixing operator in Eq.~\eqref{kaonmixingop}, while the subdominant
second operator above is smaller by a factor of $m_e/m_{\mu}$.

The limit on the branching ratio $BR(\mu \rightarrow 3e)\lesssim 10^{-12}$ 
constrains the scale of new physics from the dominant operator in Eq.~\eqref{M1dom}
to be about $\Lambda\gtrsim 100\ {\rm TeV}$, and since $\sqrt{\frac{2m_em_{\mu}}{v^2}}\sim 4 \times 10^{-5}$, we find roughly,
\begin{align}
   M_1\gtrsim \sqrt{\theta_{12}^e}
    \tan \beta_{13}
    (4\ {\rm GeV}).
       \label{mu3ebound}
\end{align}
which is weaker than the kaon mixing bound on $M_1$ in Eq.~\eqref{kaonmixingbound} by more than two orders of magnitude, depending on the amount of charged lepton mixing.

The third operator in Eq.~\eqref{M2dom} also suffers from an $m_e/m_{\mu}$ suppression factor, 
leading to an extremely weak bound
\begin{align}
   M_2\gtrsim \sqrt{\theta_{12}^e}
    \tan \beta_{23}
    (0.3\ {\rm GeV}),
       \label{mu3ebound2}
\end{align}
which is possibly weaker than the bound on $M_2$ coming from 
$\tau^- \rightarrow \mu^-\mu^+\mu^-$ ($\tau 3\mu$), as we now discuss.

\subsubsection{$\tau^- \rightarrow \mu^-\mu^+\mu^-$ ($\tau 3\mu$)}

A similar operator analysis may be performed for $\tau 3\mu$, leading to 
the two dominant operators
\begin{eqnarray}
    & \frac{1}{M_1^2}
 (\theta_{12}^e)^3(\theta_{13}^e)
    \tan^2 \beta_{13}
    \left(
    \frac{2m_{\mu}m_{\tau}}{v^2}
\right)
        (\bar \mu_R \tau_L)(\bar \mu_L \mu_R) \label{M1tau3mu}\nonumber\\
     & 
     \frac{1}{M_2^2}
 (\theta_{23}^e)
    \tan^2 \beta_{23}
       \left(
    \frac{2m_{\mu}m_{\tau}}{v^2}
\right)
         (\bar \mu_R \tau_L)(\bar \mu_L \mu_R)
         \label{M2tau3mu}
\end{eqnarray}

The limit on the branching ratio Br$(\tau\rightarrow 3\mu)\lesssim 2\times10^{-8}$ 
constrains the scale of new physics from the first operator in Eq.~\eqref{M1tau3mu}
to be about $\Lambda\gtrsim 6\ {\rm TeV}$, and since $\sqrt{\frac{2m_{\mu}m_{\tau}}{v^2}}\sim 2.5 \times 10^{-3}$, we find roughly,
\begin{align}
   M_1\gtrsim \sqrt{(\theta_{12}^e)^3(\theta_{13}^e)}
    \tan \beta_{13}
    (15\ {\rm GeV}),
       \label{tau3muM1bound}
\end{align}
which is much weaker than the kaon mixing bound on $M_1$ in Eq.~\eqref{kaonmixingbound} by about three orders of magnitude, depending on the amount of charged lepton mixing. 

The second operator in Eq.~\eqref{M2tau3mu} leads to an approximate bound
\begin{align}
   M_2\gtrsim \sqrt{\theta_{23}^e}
    \tan \beta_{23}
    (15\ {\rm GeV}),
       \label{tau3muM2bound}
\end{align}
which, although possibly stronger than the bound from $\mu3e$ in Eq.~\eqref{mu3ebound2}, 
is weaker by a factor of about 25 (for comparable mixing angles) than the bound in Eq.~\eqref{Bsmumubound}
from $B_s\rightarrow \mu^+\mu^-$.

\section{Numerical Analysis}
\label{sec:pheno}

As discussed in the last section, one can see from Eq.~\eqref{QuarkYukawa} that the factor $1/v_i$ results in flavour-changing neutral currents at tree-level: Because of it, the Yukawa couplings of the Higgses are not proportional to the mass matrices of the quarks and thus not diagonal in the same bases. For natural (i.e.~larger) values of both $\tan\beta_{13}$ and $\tan\beta_{23}$, we saw that the most stringent constraints on $M_1$ arise in general from $K^0-\bar K^0$ mixing, with $M_2$ unconstrained by it. However 
$B_s\to \mu^+\mu^-$ leads to relevant constraints on $M_2$ for CKM generation in the down sector. For CKM generation in the up-sector, these bounds can be avoided while limits on $M_1$ from $D^0-\bar D^0$ mixing and on $M_2$ from $B_s-\bar B_s$ mixing (the latter via charged Higgs-$W$ box diagrams) apply. In principle, also lepton flavour violating processes are generated, but, as discussed earlier, we find that the corresponding bounds are too weak to set relevant constraints on the parameter space. 

Before turning to the full calculation of the flavour processes to constrain the parameter space, let us discuss how the free parameters of the model can be expressed in terms of physical masses etc.

\subsection{Numerical diagonalisation of the scalar mass matrices}

As the $CP$-even mass matrix takes the same form to the $CP$-odd one, up to corrections of $O(v_i^2)$.
%the $CP$-even and the $CP$-odd mass matrices are diagonalised, approximately, by the same rotations and their masses are quasi-degenerate (see Eq.~\eqref{approx_deg}). 
Furthermore, disregarding $CP$ violation, we have symmetric and real three-by-three mass matrices for the $CP$-even, $CP$-odd and charged Higgs mass matrices with the 1-3 and 3-1 entries being zero (at order $v^0$). In general, a symmetric and real three-by-three matrix can be parametrised by three eigenvalues and three angles. However, because the 1-3 and 3-1 entries are zero, our mass matrices can be parametrized by three eigenvalues and two angles. 

This can be seen as follows: In the approximation of Eq.~\eqref{Oapprox} all scalar mass matrices are diagonalised by a common sequence of rotations $R_{12}R_{13}R_{23}$ in Eq.~\eqref{3R}, or equivalently in terms of the large $\beta_{ij}$ angles where $R_{13}R_{23}$ are given in Eq.~\eqref{eq:RHiggs}, and $R_{12}$ is the common upper block rotation,
\begin{align}
   R_{12}= \begin{pmatrix}
    \sin{\beta_{12}} & -\cos{\beta_{12}} & 0 \\
\cos{\beta_{12}} &  \sin{\beta_{12}} & 0\\
 0 & 0 & 1
    \end{pmatrix}.
    \label{R12}
\end{align}
The $R_{13}R_{23}$ transformation brings us to the Higgs basis, where only $\Phi_3^\prime$ has a VEV (see Eqs.~\eqref{R13R23} and~\eqref{PhiHiggs}). However, the Higgs basis is not unique but only defined up to arbitrary $R_{12}$ rotations, since both $\Phi_1^\prime$ and $\Phi_2^\prime$ have no vev. Nevertheless, $R_{12}$ can be determined by the requirement that we can recover the original mass matrix in the interaction bases from the mass eigenvalues and the mixing matrices as, in the 
approximation in Eq.~\eqref{Oapprox},
\begin{equation}
  \hat{m}^{2}_{\rho}= R^T_{23}R^T_{13}R^T_{12}m^{2(D)}_\rho R_{12}R_{13}R_{23}\,,
\end{equation}
where the diagonal matrix is,
\begin{equation}
    (m^{2(D)}_\rho)_{ij}=\delta_{ij}(m_{H_1}^2,m_{H_2}^2,m_h^2)\,.
\end{equation}
Therefore, in our setup with nearest-neighbour interactions, the rotation angle $\beta_{12}$ is fixed because the 1-3 and 3-1 entries of the mass matrix are approximately zero. This means 
\begin{equation}
(R^T_{23}R^T_{13}R^T_{12}m^{2(D)}_\rho R_{12}R_{13}R_{23})_{13}\approx  0\,,
\end{equation}
allows us to eliminate $\beta_{12}$ in terms of $v_1,\;v_2$, $M_1$, $M_2$, $m_h$, $\beta_{13}$, $\beta_{23}$ and the SM vev $v$ ($M_i\approx m_{A_i}\approx m_{H_i}\approx m_{H_i^\pm}$). Indeed this procedure was already followed earlier in the perturbative approximation in Eq.~\eqref{theta12}, where the large angle $\beta_{12}$ is related to the small angle $\theta_{12}$ by Eq.~\eqref{betatheta}.

As mentioned above, the $CP$-even mass matrix differs by order $v^2/m_{A_{i}}^2$ from the $CP$-odd one, which results in small rotations $\alpha_i$, depending on the quartic couplings $\lambda$, necessary to fully diagonalise the mass matrix after applying $R_{12}R_{13}R_{23}$. Note that the $O(v^2)$ effects are small such that $m_{H_{1,2}}\approx m_{A_{1,2}}\approx {m_{H_{1,2}^\pm}}\equiv M_{1,2}$ and the $\alpha$ rotations are close to zero, and we will disregard them in our phenomenological analysis. Thus we shall assume, as in Eq.~\eqref{Oapprox}:
\begin{align}
    O_A\approx O_{\pm}\approx O_H \approx O\,,
\end{align}
where $O$ results from diagonalising the bilinear mass-squared matrix discussed in Eqs.~\eqref{Phimass2} and~\eqref{OMOT} using either the small angles $\theta_{ij}$ in Eq.~\eqref{3R} or equivalently the large angles $\beta_{ij}$, which are related by Eq.~\eqref{betatheta}.

Next, let us numerically relate the entries of the quark mass matrices to the physics masses and the CKM elements. At leading order in the perturbative diagonalization, the quark masses just correspond to the diagonal elements of the mass matrix which can thus be fixed directly. Note that for this the running masses in the $\bar{\rm MS}$ scheme at the scale of the new Higgs bosons are used. For the off-diagonal elements, it is helpful to use the Wolfenstein parametrisation in Eq.~\eqref{Wolfenstein}. Note that this means that in the limit in which the CKM elements are generated soley in the up or in the down sector, not only the absolute values of the elements are determined but also the phases are know. In particular, $m^q_{12}$ is real such that the leading effect in Kaon and $D^0-\bar D^0$ is real as well and thus does not give rise to $CP$ violation but only impacts the mass difference in the corresponding system.

We can thus determine the full upper-triangle matrix for the quark masses, assuming that the CKM matrix is generated entirely in the up or in the down sector. While this determination is done perturbatively according to Eq.~\eqref{eq:Md_limit}, we then diagonalize the matrix numerically to find $U^{q}_L$ and $U^q_R$ without expanding. This will be important for $\Delta F=2$ processes, where, as we will see in the next subsection, the leading effect involves right-handed quark rotations.

\subsection{$\Delta F=2$ Processes}

The tree-level flavour-changing neutral currents in our S3HDM generate $\Delta F=2$ processes. To be specific, let us consider the effective Hamiltonian for 
$K^0-\bar K^0$ mixing.\footnote{The analogous expressions for other $\Delta F=2$ transitions follow with straightforward exchanges of indices, e.g.~$B_s-\bar B_s$ mixing is obtained by replacing 
$d$ by $b$.}
\begin{equation}
\begin{aligned}
{\cal H} &= \sum\limits_i {{C^{(\prime)}_i}{O_i^{(\prime)}}} ,\\
{O_1^{(\prime)}} &= \left( {{{\bar s}_a }{\gamma ^\mu }{P_{L(R)}}{d_a }} \right)\left( {{{\bar s}_b }{\gamma _\mu }{P_{L(R)}}{d_b }} \right),\\
{O_2^{(\prime)}} &= \left( {{{\bar s}_a }{P_{L(R)}}{d_a }} \right)\left( {{{\bar s}_b }{P_{L(R)}}{d_b }} \right),\\
{O_3^{(\prime)}} &= \left( {{{\bar s}_a }{P_{L(R)}}{d_b }} \right)\left( {{{\bar s}_b }{P_{L(R)}}{d_a }} \right),\\
{O_4} &= \left( {{{\bar s}_a }{P_L}{d_a }} \right)\left( {{{\bar s}_b }{P_R}{d_b }} \right),\\
{O_5} &= \left( {{{\bar s}_a }{P_L}{d_b }} \right)\left( {{{\bar s}_b }{P_R}{d_a }} \right),
\end{aligned}
\end{equation}
where $a$ and $b$ are color indices. Only the Wilson coefficients
\begin{equation}
  \begin{array}{l}
{C_2} = -\sum_n\dfrac{1}{{2m_{n}^2}}{\left( {\hat\Gamma _{12}^{d,n*}} \right)^2}\\
{{C}_2^\prime} = -\sum_n\dfrac{1}{{2m_{n}^2}}{\left( {\hat\Gamma _{21}^{d,n}} \right)^2}\\
{C_4} = -\sum_n\dfrac{1}{{m_{n}^2}}\hat\Gamma _{21}^{d,n}\hat\Gamma _{12}^{d,n*}
\end{array}
\label{eq:DF2WC}
\end{equation}
receive non-zero contributions at tree-level~\cite{Crivellin:2013wna}. Here $n$ runs over $H_{1,2}$ and $A_{1,2}$, and $\hat\Gamma^{d,H_k}\equiv\Gamma^{d,H_k}/\sqrt2$, $\hat\Gamma^{d,A_k}\equiv i\,\Gamma^{d,A_k}/\sqrt2$ are the couplings defined by $-\mathcal{L}\supset \phi_n\,\bar d_L\hat\Gamma^{d,n}d_R+{\rm h.c.}$, cf.~Eq.~\eqref{downtypecouplings}. As discussed previously, in the limit of small mixing among the $CP$-even Higgses (which is naturally realised if they are heavy), the coupling of $A$ is $i$ times the coupling of $H$. Thus, for $m_{A_{1}}\approx m_{H_{1}}$ and $m_{A_{2}}\approx m_{H_{2}}$ it follows that $C_2\approx C_2^\prime\approx 0$, as we have seen in the last section. Furthermore, due to the upper-triangular form of our quark mass matrices, $C_4$ is only non-zero if we do not neglect the right-handed rotations, even though they are suppressed by small quark mass ratios. Thus, even being formally subleading, these rotations have a numerically relevant impact on the phenomenology as $C_4$ results in the dominant effect in $\Delta F=2$ processes. 
%To include them, we determine the upper-triangular down-type mass matrix perturbatively from the quark masses and the CKM elements, as in Eq.~\eqref{eq:Md_limit}. However, we then diagonalize this matrix numerically to find $U^{d}_L$ and $U^d_R$ and calculate $C_4$, which gives, as expected, the dominant numerical contribution to $K^0-\bar K^0$ mixing.

Using the 2-loop RGE~\cite{Buras:2001ra,Ciuchini:1997bw}, $O_2$ mixes with $O_3$ and $O_4$ with $O_5$. At the low scale {(indicated by the hat on the operators)} of $2$\,GeV for Kaon and $D^0-\bar D^0$ mixing and the $B$ meson mass for $B_s$ mixing, the matrix elements are given by
\begin{align}
\langle {K}^0 | \hat{O}_1 | \bar K^0 \rangle &= \frac{1}{3} M_K f_K^2 B_1, \\[6pt]
\langle {K}^0 | \hat{O}_2 | \bar K^0 \rangle &= -\frac{5}{24} 
\left( \frac{M_K}{m_s + m_d} \right)^2 
M_K f_K^2 B_2, \\[6pt]
\langle {K}^0 | \hat{O}_3 | \bar K^0 \rangle &= \frac{1}{24} 
\left( \frac{M_K}{m_s + m_d} \right)^2 
M_K f_K^2 B_3, \\[6pt]
\langle {K}^0 | \hat{O}_4 | \bar K^0 \rangle &= \frac{1}{4} 
\left( \frac{M_K}{m_s + m_d} \right)^2 
M_K f_K^2 B_4, \\[6pt]
\langle {K}^0 | \hat{O}_5 | \bar K^0 \rangle &= \frac{1}{12} 
\left( \frac{M_K}{m_s + m_d} \right)^2 
M_K f_K^2 B_5.
\end{align}
where $B$ are the bag factors calculated by lattice QCD~\cite{FlavourLatticeAveragingGroupFLAG:2024oxs}. The quark masses in the $\overline{\rm MS}$-scheme should be taken at the low scale as well. The mass difference in the Kaon system is then given by $\Delta m_K=2\,{\rm Re}\langle K^0|H|\bar K^0\rangle$, which in our case is dominated by $C_4\langle K^0|\hat O_4|\bar K^0\rangle$, while $CP$ violation, encoded in $\epsilon$, is generated by the imaginary part of the matrix element. Note that the reduced mass for Kaons $\frac{M_K}{m_s + m_d}$ is much larger than for $D^0$ mesons $\frac{M_D}{m_c + m_u}$, which results in stronger bounds in the down sector than in the up sector, as we will see later.

Because the calculations of the mass differences in $K^0-\bar K^0$ and $D^0-\bar D^0$ mixing are both plagued by long-distance hadronic effects~\cite{FlavourLatticeAveragingGroupFLAG:2024oxs} (the latter even more) we will assume that not more than 50\% and 100\% of it, respectively, is generated by NP. For $B_s-\bar B_s$ mixing and $\epsilon_K$ we allow for a $30\%$ NP effect w.r.t.~the SM~\cite{UTfit:2005ras}.

\subsection{$B_s\to \mu^+\mu^-$}

Neither $K^0-\bar K^0$ nor $B^0_s-\bar B_s^0$ mixing provides relevant bounds on $M_2$ as we have seen in the last section. Thus, a measurable effect in $B_s\to \mu^+\mu^-$ is possible (for small $M_2$) because scalar operators lead to chiral enhancement in the decay rate. Defining the effective Lagrangian as
\begin{equation}
\mathcal{L} = \frac{G_F\,\alpha}{\sqrt{2}\,\pi}\,V_{tb}V_{ts}^{*}\!\!\!\!
\sum_{i=10,S,P}\!\!\!\!\left(C_i\,\mathcal{O}_i + C_i'\,\mathcal{O}_i'\right) + \text{h.c.},
\end{equation}
with
\begin{align}
\mathcal{O}_{10} &= (\bar{s}\gamma_\mu P_L b)(\bar{\mu}\gamma^\mu\gamma_5\mu),  \nonumber\\
\mathcal{O}_S &= m_b\,(\bar{s}P_R b)(\bar{\mu}\mu), \\
\mathcal{O}_P &= m_b\,(\bar{s}P_R b)(\bar{\mu}\gamma_5\mu), \nonumber
\end{align}
the branching ratio is given by
\begin{equation}
\begin{aligned}
\mathcal{B}(B_s\to\mu^+\mu^-) = \frac{G_F^2\,\alpha^2}{16\pi^3}\,
|V_{tb}V_{ts}^{*}|^2\, f_{B_s}^2\, m_{B_s}\, \tau_{B_s}\, m_\mu^2
\\\qquad\times\sqrt{1-\frac{4m_\mu^2}{m_{B_s}^2}}
\left[\,|P|^2 + \left(1-\frac{4m_\mu^2}{m_{B_s}^2}\right)|S|^2\right],
\end{aligned}
\end{equation}
where
\begin{align}
P &= C_{10}-C_{10}' + \frac{m_{B_s}^2}{2m_\mu}\,\frac{m_b}{m_b+m_s}\,\left(C_P-C_P'\right),\nonumber\\
S &= \frac{m_{B_s}^2}{2m_\mu}\,\frac{m_b}{m_b+m_s}\,\left(C_S-C_S'\right),
\end{align}
and $\alpha$ is the fine-structure constant and $G_F$ the Fermi constant. The primed operators are obtained from the unprimed ones by exchanging $P_L$ and $P_R$. For the numerical evaluation we use $C_{10}^{\rm SM}\approx -4.17$~\cite{Bobeth:2013uxa}.

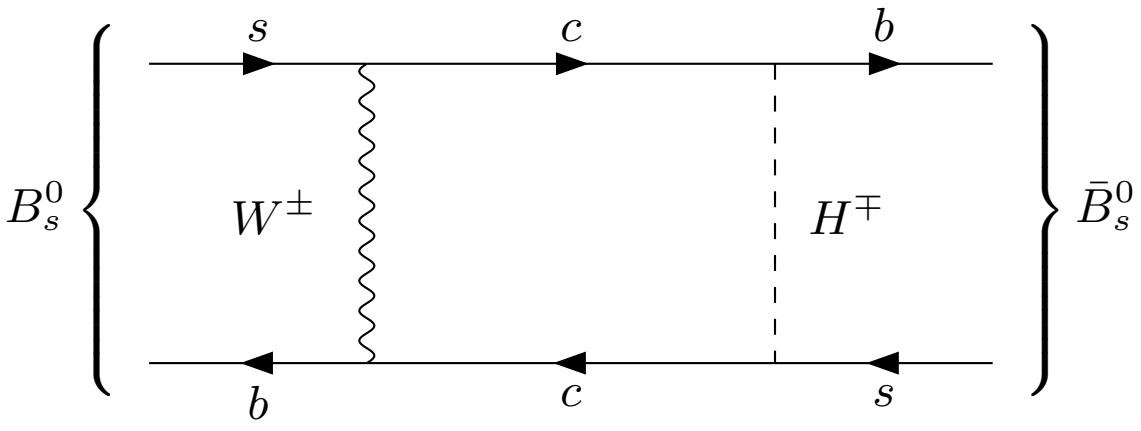
\begin{figure}[t]
\begin{center}
\begin{tikzpicture}[scale=0.9]
  % external points
  \coordinate (i1) at (-1.6, 2.2);
  \coordinate (i2) at (-1.6, 0.0);
  \coordinate (f1) at ( 4.6, 2.2);
  \coordinate (f2) at ( 4.6, 0.0);
  % box corners
  \coordinate (v1) at (0.0, 2.2);
  \coordinate (v2) at (3.0, 2.2);
  \coordinate (v3) at (0.0, 0.0);
  \coordinate (v4) at (3.0, 0.0);

  % quark lines: start / end / label anchor / arrow direction (deg) / label
  % upper line s -> c -> b; lower line has fermion flow s -> c -> b
  % from right to left, i.e. incoming bbar and outgoing sbar
  \foreach \qstart/\qend/\qanchor/\qangle/\qname in {
      i1/v1/south/0/s,   v1/v2/south/0/c,   v2/f1/south/0/b,
      f2/v4/north/180/s, v4/v3/north/180/c, v3/i2/north/180/b}
  {
    \draw (\qstart) -- coordinate (qmid)
          node[midway, anchor=\qanchor, inner sep=4pt] {$\qname$} (\qend);
    % arrowhead: filled triangle at the midpoint
    \fill[shift={(qmid)}, rotate=\qangle]
         (0.13,0) -- (-0.11,0.085) -- (-0.11,-0.085) -- cycle;
  }

  % W boson: hand-drawn sine wave from v3 (0,0) up to v1 (0,2.2)
  \draw[domain=0:2.2, samples=200, smooth, variable=\t]
       plot ({0.055*sin(\t*360/0.22)}, \t);
  \node[left=6pt] at (0, 1.1) {$W^{\pm}$};

  % charged Higgs
  \draw[dashed] (v2) -- (v4);
  \node[right=3pt] at (3.0, 1.1) {$H^{\mp}$};

  % meson labels with braces
  \node[left]  at (-1.65, 1.1)
       {$B_s^0\left\{\rule[-1.2cm]{0pt}{2.4cm}\right.$};
  \node[right] at ( 4.65, 1.1)
       {$\left.\rule[-1.2cm]{0pt}{2.4cm}\right\}\bar B_s^0$};
\end{tikzpicture}
\end{center}
    \caption{Mixed $W^\pm$-$H^\pm$ box diagram contributing to $B_s-\bar B_s$ mixing in the presence of flavour violation in the up-sector. Note that our flavour structure, i.e.~the upper-right triangular form, suppresses the contribution of the top quark.}
    \label{fig:BsBox}
\end{figure}

With the couplings $\hat\Gamma^{d,n}$ defined below Eq.~\eqref{eq:DF2WC}, and $\hat\Gamma^{\ell,n}$ defined analogously for the charged leptons (cf.~Eq.~\eqref{approxchargedleptoncouplings}), we find
\[\begin{array}{l}
{{\cal C}_S} = \dfrac{1}{{\dfrac{{{G_F}{\mkern 1mu} \alpha }}{{\sqrt 2 {\mkern 1mu} \pi }}{\mkern 1mu} {V_{tb}}V_{ts}^*}}\sum_n\dfrac{{\hat\Gamma _{23}^{d,n}\left( {\hat\Gamma _{22}^{\ell ,n} + \hat\Gamma _{22}^{\ell ,n*}} \right)}}{{2{m_b}{\mkern 1mu} m_n^2}},\\
{{\cal C}_P} = \dfrac{1}{{ \dfrac{{{G_F}{\mkern 1mu} \alpha }}{{\sqrt 2 {\mkern 1mu} \pi }}{\mkern 1mu} {V_{tb}}V_{ts}^*}}\sum_n\dfrac{{\hat\Gamma _{23}^{d,n}\left( {\hat\Gamma _{22}^{\ell ,n} - \hat\Gamma _{22}^{\ell ,n*}} \right)}}{{2{m_b}{\mkern 1mu} m_n^2}},\\
{{\cal C}'_S} = \dfrac{1}{{\dfrac{{{G_F}{\mkern 1mu} \alpha }}{{\sqrt 2 {\mkern 1mu} \pi }}{\mkern 1mu} {V_{tb}}V_{ts}^*}}\sum_n\dfrac{{\hat\Gamma _{32}^{d,n*}\left( {\hat\Gamma _{22}^{\ell ,n} + \hat\Gamma _{22}^{\ell ,n*}} \right)}}{{2{m_b}{\mkern 1mu} m_n^2}},\\
{{\cal C}'_P} = \dfrac{1}{{ \dfrac{{{G_F}{\mkern 1mu} \alpha }}{{\sqrt 2 {\mkern 1mu} \pi }}{\mkern 1mu} {V_{tb}}V_{ts}^*}}\sum_n\dfrac{{\hat\Gamma _{32}^{d,n*}\left( {\hat\Gamma _{22}^{\ell ,n} - \hat\Gamma _{22}^{\ell ,n*}} \right)}}{{2{m_b}{\mkern 1mu} m_n^2}},
\end{array}\]
Note that here, $m_b$ should be evaluated in the $\overline{\rm MS}$-scheme at the matching scale in order to cancel the scale dependence, as the Yukawa couplings are defined at the scale as well.

\subsection{$W$-$H^\pm$ box effect in $B_s-\bar B_s$ mixing}

Flavour-changing $t-c$ neutral currents are nearly unconstrained unless the new Higgses are lighter than the top mass where $t\to Hc$ would be kinematically allowed. Therefore, to constrain $\tan\beta_{23}$ and $M_2$ from up-type quark flavour violation, we have to consider the effect of charged Higgses in $B$ decays, i.e.~$b\to s\gamma$, $b\to s\ell^+\ell^-$ and $B_s-\bar B_s$ mixing, all induced in this case at the loop-level. Due to our specific flavour structure, it turns out that the (pure) charged Higgs effects in $b\to s\gamma$, $b\to s\ell^+\ell^-$ and $B_s-\bar B_s$ are suppressed by small masses, rendering the mixed charged Higgs $W$ box the dominant contribution (see Fig.~\ref{fig:BsBox}). For the explicit formula, we refer the interested reader to Ref.~\cite{Crivellin:2013wna}.

\subsection{Results}

\begin{figure*}[t]
    \centering
\includegraphics[width=0.49\textwidth]{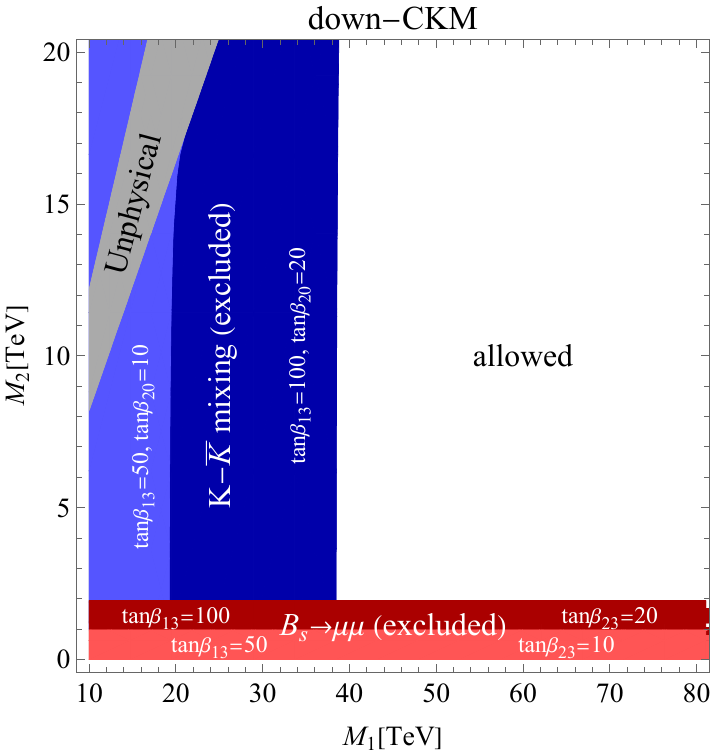}
\includegraphics[width=0.49\textwidth]{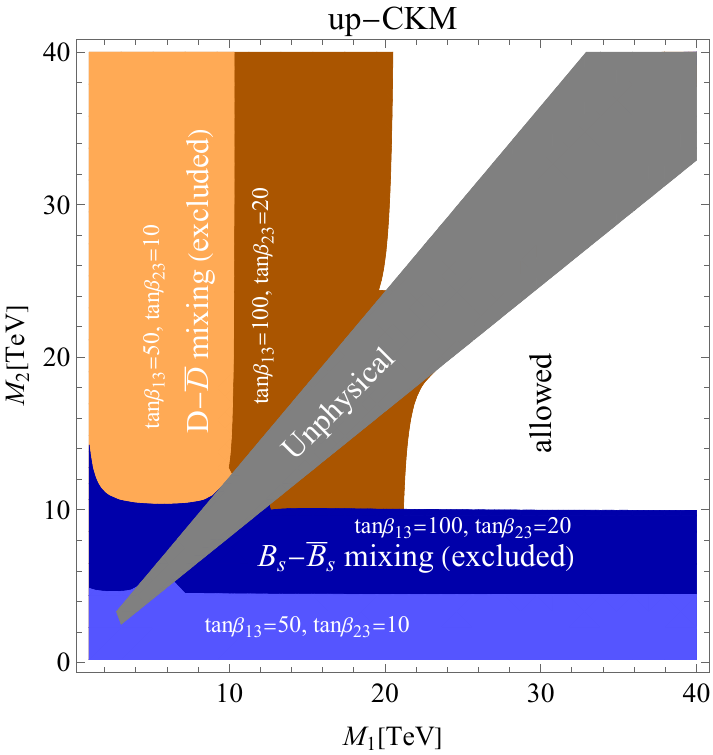}
    \caption{Left: Excluded regions from $K^0-\bar K^0$ mixing (blue) and excluded region from $B_s\to \mu^+\mu^-$ (red) in the $M_1$-$M_2$ plane for $\tan\beta_{13}=100$ and $\tan\beta_{23}=20$ (dark) and $\tan\beta_{13}=50$ and $\tan\beta_{23}=10$ (light) assuming CKM generation in the down-sector. Right: Excluded regions from $D^0-\bar D^0$ mixing (orange) and $B_s-\bar B_s$ mixing (blue) in the $M_1$-$M_2$ plane for $\tan\beta_{13}=100$ and $\tan\beta_{23}=20$ (dark) and $\tan\beta_{13}=50$ and $\tan\beta_{23}=10$ (light)  assuming CKM generation in the up-sector. The grey regions are unphysical in the sense that, with our structure of the bi-linear terms, the corresponding values of the masses (for given values of $\tan\beta_{13}$ and $\tan\beta_{23}$) cannot be achieved. The allowed region in both plots is uncoloured (white).}
    \label{fig:UpDownSector}
\end{figure*}

Let us first consider the cases in which the CKM matrix is entirely generated in the up or entirely in the down sector. As we have seen, all parameters in the Yukawa sector can then be fixed by the physics quark masses in the CKM elements. In this case, the effect in $K^0-\bar K^0$ or $D^0-\bar D^0$, for the case of CKM generation and in the down and in the up sector, respectively, is real (to a very good approximation) as $V_{cd}$ and $V_{us}$ are real in the standard CKM parametrization. As can be seen in Fig.~\ref{fig:UpDownSector}, both the constraints from $K^0-\bar K^0$ mixing (left) and $D^0-\bar D^0$ mixing (right) are, to a good approximation, only sensitive to $\tan^2\beta_{13}/M_1^2$. However, one can put bounds on $\tan^2\beta_{23}/M_2^2$ from $B_s\to\mu^+\mu^-$ (for CKM generation in the down sector) and $B_s-\bar B_s$ mixing (for CKM generation in the up sector). The grey regions in Fig.~\ref{fig:UpDownSector} are unphysical in the sense that for the given values of $\tan\beta_{13,23}$, the respective masses cannot be obtained due to our nearest-neighbour structure of the bi-linear terms (i.e.~the vanishing of the 1-3 and 3-1 entries) for the used values of $\tan\beta_{13}=100,50$ and $\tan\beta_{23}=20,10$.

\begin{figure*}[t]
    \centering
\includegraphics[width=0.51\textwidth]{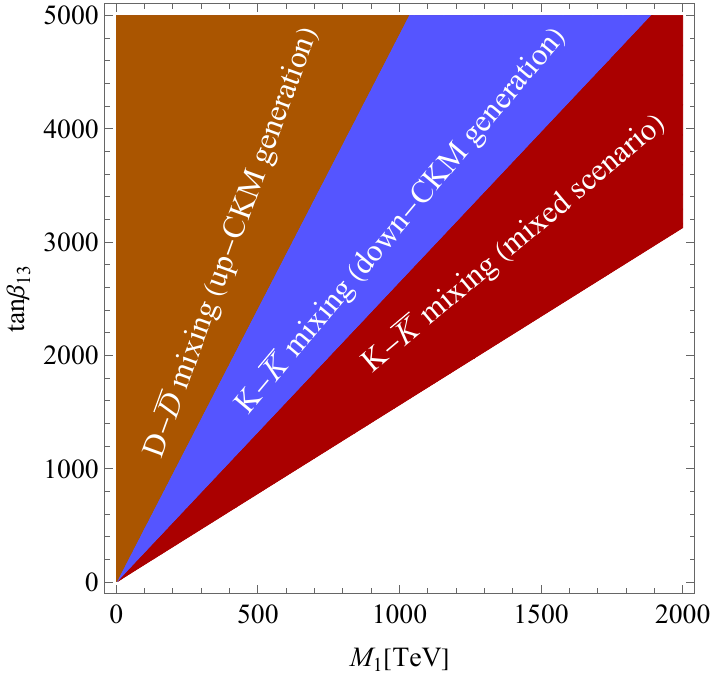}
\includegraphics[width=0.475\textwidth]{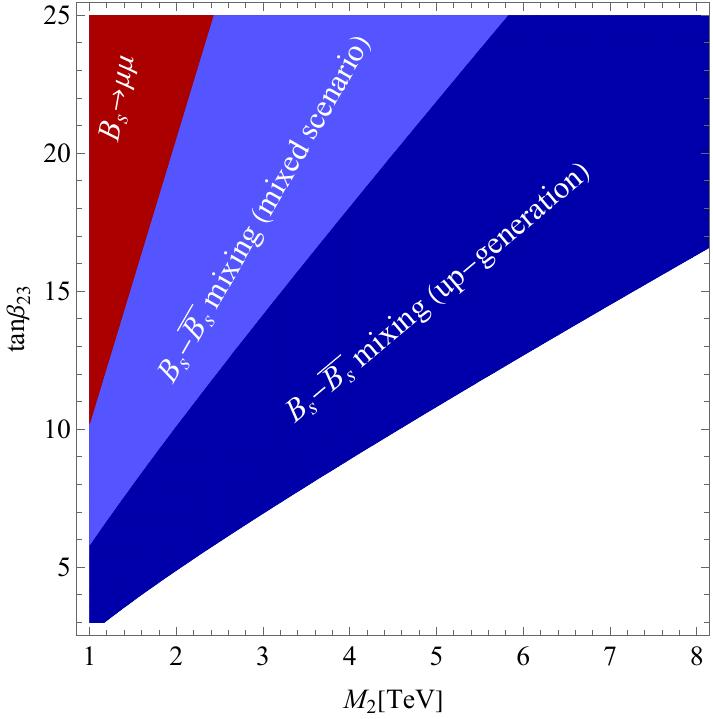}
    \caption{Excluded regions in the $M_1$-$\tan\beta_{13}$ plane (left) and $M_2$-$\tan\beta_{23}$ plane (right) from $K^0-\bar K^0$, $D^0-\bar D^0$ mixing and $B_s\to \mu^+\mu^-$. ``up(down)-CKM generation'' means that all CKM angles are generated in the up(down) sector. For the mixed scenario, we assumed that the corresponding CKM angles are generated half in the up and half in the down sector, with a complex phase of Arg$[m_{12,23}^d]=0.1$ {with the stronger kaon constraint then coming from $\varepsilon_K$}. The constraints from $B_s\to \mu^+\mu^-$ applies to CKM generation in the down-sector. Note that the bounds depicted are, to a good approximation, independent of the parameters not plotted.}\label{fig:M1M2} 
\end{figure*}

In Fig.~\ref{fig:M1M2} we show the allowed regions in the $M_1-\tan\beta_{13}$ (left) and $M_2-\tan\beta_{23}$ planes, assuming $M_1\gg M_2$. In addition to the two cases with full CKM generation in the up and in the down sector, we show a mixed scenario in which the Cabibbo angle is generated half in the down-sector and half in the up sector. In this case, there is the possibility of having a complex phase such that effects in $\epsilon_K$ are obtained, which leads to even stronger bounds already for a phase of $0.1$ (which we choose here), as can be seen from the red region in the left plot of Fig.~\ref{fig:M1M2}. Note that the boundaries of the regions in Fig.~\ref{fig:M1M2} are nearly straight. This can be explained by an approximate (accidental) cancellation between the effect of running the Yukawa couplings to the matching scale (of the order $M_1$) and the RGE evolution of the effective operators from the matching scale to the low scale as we have seen analytically in the previous section.

%Because of the huge top mass, $V_{cb}m_t\gg m_c$ and $|V_{ub}m_t|\gg m_u$. Therefore, to have the maximum number of order-one (but perturbative) parameters, $\tan\beta_{31}\approx \red{1/|V_{ub}|}$ and $\tan\beta_{31}\approx \red{1/|V_{cb}|}$. In this region of parameter space, $\tan\beta_{31}$ and $M_1$ are constrained by $D^0-\bar D^0$ mixing as shown in the right plot of Fig.~\ref{fig:M1M2}.

\section{Generalisation to N-Higgs doublets}
\label{sec:extension}

Because three vevs cannot fully accommodate the hierarchy of the measured masses and mixing angles, {i.e.~for all Yukawa couplings being order one,} one may readily extend the model to include N-Higgs doublets $\Phi_i$, where $i=1,\ldots,N$, with hierarchical vevs arising from sequential nearest neighbour interactions controlled by the 
$U(1)_X$ charges:
\begin{equation}
Q_X(\Phi_i)=i-N,
\qquad
Q_X(S)=-\frac{1}{2}.
\end{equation}
The allowed nearest-neighbour terms are
\begin{equation}
V_{\Phi^2S^2}
=\sum_{i=1}^{N-1}
\left[
\kappa_{i,i+1}S^2\Phi_i^\dagger\Phi_{i+1}
+\mathrm{h.c.}
\right].
\end{equation}

After $S$ acquires a vev, we define the induced nearest-neighbour bilinears by
\begin{equation}
m_{i,i+1}^2=-\kappa_{i,i+1}v_S^2.
\end{equation}
The Higgs mass-squared
matrix in Eq.~\eqref{Phimass2} is generalised to the $N\times N$ tridiagonal matrix:
\begin{equation}
\begin{pmatrix}
M_1^2&-m_{12}^2&0&\cdots&0\\
-m_{12}^2&M_2^2&-m_{23}^2&\ddots&\vdots\\
0&-m_{23}^2&M_3^2&\ddots&0\\
\vdots&\ddots&\ddots&\ddots&-m_{N-1,N}^2\\
0&\cdots&0&-m_{N-1,N}^2&M_N^2
\end{pmatrix}.
\end{equation}
We take
\begin{equation}
M_N^2<0,\qquad M_i^2>0\quad(i<N),
\end{equation}
so that electroweak symmetry breaking is driven predominantly by $\Phi_N$, leading to a hierarchy of vevs,
\begin{equation}
v_1\ll v_2\ll\cdots\ll v_{N-1}\ll v_N\simeq v.
\end{equation}
The quarks and leptons may then be assigned various charges under $U(1)_X$, leading to a richer more natural Froggatt-Nielsen structure~\cite{Froggatt:1978nt} mediated by sequential Higgs mixing~\cite{Allanach:1997ha}. 
In fact, one might go as far to construct a private Higgs model in which each fermion multiplet couples to its own Higgs~\cite{Porto:2007ed}.
With such generalisations it may not be necessary to use non-invertible symmetry, a normal $U(1)_X$ family symmetry may suffice.
The models may be further generalised to supersymmetric models with separate nearest-neighbour chains of up- and down-type Higgs doublets, providing a natural way of accounting for $m_b\ll m_t$ and the stronger mass hierarchy in the up-type quark sector, as was done in Ref.~\cite{Allanach:1997ha}.

\section{Conclusions}
\label{sec:conclusion}

In this work, we {have} proposed and analysed the UV-complete and renormalisable sequential three-Higgs-doublet model (S3HDM), in which the hierarchies of the quark and charged-lepton masses, as well as the smallness of the quark mixing angles, are (partially) explained by a hierarchy of Higgs vevs. The three Higgs doublets $\Phi_{1,2,3}$ carry charges under a non-invertible $U(1)_X$ symmetry $[2],[1],[0]$, while a SM-singlet scalar $S$ carries charge $[1/2]$. As a consequence, only the nearest-neighbour couplings $S^2\Phi_1^\dagger\Phi_2$ and $S^2\Phi_2^\dagger\Phi_3$ are allowed at the renormalisable level, so that, once $S$ acquires its vev and is integrated out, the bilinear mass matrix of the doublets is tridiagonal, see Eq.~\eqref{Phimass2}. If only $\Phi_3$ has a negative mass squared term, while $\Phi_{1,2}$ have large positive masses ($M_{1,2}$), electroweak symmetry breaking is driven by $\Phi_3$, while $\Phi_2$ and $\Phi_1$ acquire induced vevs $v_2\simeq (m_{23}^2/M_2^2)\,v_3$ and $v_1\simeq (m_{12}^2/M_1^2)\,v_2$, where $m_{ij}^2\ll M_{1,2}$,
i.e.\ $v_1\ll v_2\ll v_3\simeq v$. This hierarchy can be read off from Froggatt--Nielsen-like diagrams in which heavy Higgs doublets, instead of heavy vector-like fermions, propagate along the Higgs line.

In the quark sector, the left-handed doublet $Q_i$ of the $i$-th family carries the same {$U(1)_X$} charge as $\Phi_i$, while the right-handed quarks are neutral. The non-invertible symmetry $U(1)_X$, whose fusion rules identify opposite charges, allows $Q_i$ to form invariants with both $\Phi_i$ and $\tilde\Phi_i$, such that up- and down-type quark masses arise. The resulting mass matrices can be brought into an upper triangular form without loss of generality, with {the three} rows being proportional to $v_1$, $v_2$ and $v_3$, {respectively}. This yields hierarchical masses and small left-handed {quark} mixing angles, $\theta^q_{12}\sim v_1/v_2$, $\theta^q_{23}\sim v_2/v_3$ and $\theta^q_{13}\sim v_1/v_3$ and further suppressed right-handed ones (by small quark mass ratios). The CKM matrix arises from the misalignment of the up- and down-type rotations. In the limit that it is fully generated in the up or in the down sector, all Yukawa couplings are determined.
 
In the lepton sector, the roles of the left- and right-handed fields are interchanged w.r.t.~the quark sector: the right-handed charged leptons $e_R^i$ carry the respective charges of $\Phi_i$, while the lepton doublets are neutral, allowing large lepton mixing. The charged-lepton mass matrix is thus lower triangular, giving hierarchical masses but small left-handed charged-lepton mixing. However, the large angles of the PMNS matrix can originate from the Weinberg operator, which is dominated by $\Phi_3$ and hence non-hierarchical. It can be generated by a type~I seesaw mechanism, either with $U(1)_X$ neutral right-handed neutrinos and an anarchic Majorana mass matrix, or with right-handed neutrinos charged {under $U(1)_X$} like $e_R^i$, in which case sequential right-handed neutrino dominance with strongly hierarchical right-handed neutrino masses emerges.

The physical scalar spectrum consists of the SM-like Higgs boson $h$ and two sets of heavy states, $(H_i,A_i,H_i^\pm)$ with $i=1,2$, which are quasi-degenerate {specified by two} masses $M_i$, {one} for each set. Because of the nearest-neighbour structure, the otherwise arbitrary rotation angle in the Higgs basis is fixed, so that the scalar sector relevant for flavour physics is parametrized by $M_1$, $M_2$, $\tan\beta_{13}\simeq v_3/v_1$ and $\tan\beta_{23}=v_3/v_2$. Since the Yukawa couplings and quark masses are not diagonal in the same basis, the heavy Higgs bosons mediate flavour-changing neutral currents at tree level, while the couplings of $h$ remain flavour diagonal in the decoupling limit. Although the quasi-degeneracy of $H_i$ and $A_i$ cancels their contributions to $C_2$ and $C_2'$ in $\Delta F=2$ processes, the remaining effects, even though suppressed by light-quark masses still give strong constraints (e.g.~$C_4\propto m_dm_s\tan^2\beta_{13}/M_1^2$ for kaon mixing). In particular, for CKM generation in the down sector, $K^0-\bar K^0$ mixing constrains $M_1/\tan\beta_{13}$, and $B_s\to\mu^+\mu^-$ constrains $M_2/\tan\beta_{23}$. For CKM generation in the up sector, the corresponding bounds come from $D^0-\bar D^0$ mixing and from $W$--$H^\pm$ box contributions to $B_s-\bar B_s$ mixing. Lepton flavour violating decays, such as $\mu\to 3e$ and $\tau\to 3\mu$, give much weaker bounds which are not relevant for phenomenology. 

The S3HDM does not perfectly describe all the quark mass hierarchies, for example, the top-bottom mass hierarchy $m_b\ll m_t$ will not be explained, but it does help to explain the broad feature of quark inter-generational mass hierarchies and mixing. It is a starting point for more extended models involving additional heavy Higgs doublets in which all quark mass hierarchies are explained by FN Higgs-line mixing~\cite{Allanach:1997ha}, 
which is equivalent to the nearest-neighbour mechanism discussed here, 
although the present analysis goes well beyond the mass insertion approximation usually applied to FN models. Indeed, the nearest-neighbour mechanism generalises straightforwardly to $N$ Higgs doublets, which can account more fully for the observed fermion mass and mixing hierarchies, and also to  upersymmetric models with separate nearest-neighbour chains of up- and down-type Higgs doublets, allowing a more natural explanation of the different up- and down-type mass hierarchies, as well as addressing the big hierarchy problem of the smallness of Higgs masses compared to the Planck scale.

In summary, the S3HDM represents a minimal and novel approach to the fermion mass hierarchy problem based on a 3HDM plus {a high-scale singlet}, with all interactions controlled by a non-invertible $U(1)_X$ symmetry. Whereas FN models generally involve large chains of heavy Higgs ``messengers'', the model here is remarkably simple, involving just two heavy Higgs doublets ``messengers'' plus one light one. 
We have discussed the phenomenology of the resulting effective Higgs sector in some considerable detail, both analytically and numerically, providing accurate predictions for flavour-changing processes.
The main virtue of the present model is therefore its completeness and simplicity, allowing a thorough detailed analysis, leading to experimental predictions in the Higgs sector which may be representative of a more complete model. It could be viewed as {one small} step beyond the SM towards understanding quark and lepton mass and mixing hierarchies arising from heavy Higgs mixing.

\section*{Acknowledgments}
We would like to thank the organisers of the Moriond Electroweak Conference 2026, where this work was started.
SFK acknowledges the STFC Consolidated Grant ST/X000583/1 and is funded by a Leverhulme Trust Emeritus Fellowship Grant. 

\bibliography{bib}

\end{document}